# A Single Stage Current-Fed Dual-Active-Bridge Microinverter with Intrinsic Active Power Decoupling

Xipei Yu, *Student member, IEEE*, Tianyi Jiang, *Student member, IEEE*, Qiang Li, *Senior Member, IEEE,* Liyan Zhu, *Member, IEEE*

***Abstract*—Conventional single stage microinverters rely on bulky electrolytic capacitors to buffer the double line frequency power ripple inherent in single-phase power conversion. This paper repurposes the existing clamping capacitor of a current-fed dual active bridge converter as an active energy buffer, achieving intrinsic active power decoupling (APD) without any additional power switches or passive components. The proposed method reduces the required decoupling capacitance by at least 95% compared to passive decoupling. A multi-layer optimization is developed to minimize conduction and switching losses. A 300 W, 200 kHz GaN-based prototype validates the design: the input double line frequency current ripple is effectively eliminated, with a peak efficiency of 96.9% and a 2.2 W/$cm^3$ power density.**

## I. INTRODUCTION

Renewable energy has emerged as a cornerstone of the global transition toward sustainable energy systems, offering an alternative to fossil fuels. Driven by concerns regarding climate change and energy security, the global adoption of solar photovoltaic (PV) technologies has accelerated dramatically[1], [2].

Concurrently, innovations in power electronics, especially the advancement of microinverter technology, have significantly enhanced the performance and reliability of solar PV systems[3]. Unlike conventional string inverters, microinverters employ a module-level architecture that enables independent maximum power point tracking (MPPT) for each panel. This decentralized approach mitigates losses caused by partial shading and module mismatch, while enhancing system safety and reliability[4].

Consequently, microinverters have become a key enabling technology in modern solar energy systems, maximizing energy harvest, enhancing system flexibility, and supporting the continued global transition toward clean and sustainable energy solutions[5].

State-of-the-art microinverter architectures are generally categorized into two stage and single stage topologies[6], [7]. Two stage microinverters utilize a dedicated DC/DC stage for MPPT followed by a DC/AC stage for grid integration[8], [9]. However, this architecture typically requires a bulky electrolytic capacitor on the intermediate DC link for energy buffering. This compromises system reliability due to the limited lifespan of electrolytic capacitors. Furthermore, the additional conversion stage increases circuit complexity and power losses[10].

In contrast, single stage microinverters integrate DC/DC and DC/AC functions into a single DC/AC stage. By eliminating the intermediate energy storage stage, these designs offer superior power density, reduced component counts, and lower costs [11], [12]. Despite these advantages, the elimination of large electrolytic capacitors introduces a significant challenge: the system must effectively decouple the double-line frequency ripple inherent in single-phase power conversion. The conventional passive power decoupling practice involves placing a high-value capacitor in parallel with the PV panel[13], [14]. However, because the PV panel operates at a relatively constant voltage, a large capacitance is required to minimize voltage ripple. This again necessitates electrolytic capacitors, which have a limited lifetime and increase the system volume.

To overcome this bottleneck, active power decoupling (APD) methodologies have been widely investigated[15]. APD techniques divert the double-line-frequency ripple energy into an auxiliary or existing storage element, allowing a drastic reduction in the required capacitance. Various APD topologies have been explored in literature. The authors in [16] implemented a full bridge converter as a series-stacked buffer; despite its merits, the associated analysis was restricted to small-signal models, and comprehensive power decoupling was not fully realized in practical operation. Interleaved configurations have also been explored, such as the center-tapped capacitor buck converter proposed in [17]. While this method facilitates decoupling, the reliance on a specialized center-tapped transformer increases design complexity and overall system cost. Furthermore, the absence of a rigorous optimization framework limits its performance.

Therefore, an APD method that simultaneously minimizes the component count, the decoupling capacitance, and the system volume of single stage microinverters is still lacking. This paper addresses this need by proposing an APD strategy that leverages the existing DC-side clamping capacitor, as illustrated in Fig. 1. By utilizing the inherent hardware architecture, the system achieves effective power decoupling without the integration of auxiliary components. Compared with the single-capacitor APD methods in the literature, the proposed approach further reduces the required capacitance, and it is supported by a systematic loss-oriented co-optimization of the hardware and control parameters.

The major contributions are summarized as follows:

1) Repurpose clamping capacitor for APD: Power decoupling is realized inherently without adding auxiliary power switches or passive components. This significantly reduces system cost while enhancing overall power density.
2) Modulation for current-fed dual active bridge (DAB) for APD: The primary-side duty cycle is dedicated to APD, whereas the phase shift determines the AC output current, so that the two objectives are controlled independently. This enables a 95% reduction in the required capacitance compared with conventional passive decoupling.

3) Holistic multi-layer optimization framework: A comprehensive optimization framework spanning both hardware parameters and control variables is established to minimize conduction and switching losses while preserving primary-side ZVS across the entire line cycle.

The scope of this work is deliberately confined to the power stage and its modulation. Specifically, this paper focuses on (i) using the existing clamping capacitor of the current-fed DAB as the APD buffer through duty-cycle control, (ii) the analytical modeling of the four operating modes, power transfer, and ZVS conditions, and (iii) the loss-oriented co-optimization of $N$, $L_{\mathrm{k}}$, $C_{\mathrm{p}}$, and $U_{\mathrm{cpmax}}$, validated on a 300 W prototype. The following aspects are outside the scope of this paper: the MPPT algorithm, for which the PV operating voltage is assumed to be provided by an existing MPPT stage; grid synchronization and anti-islanding; closed-loop current-control design and dynamic testing, since the optimized modulation trajectories are applied through look-up tables; grid-code compliance testing, including harmonic (THD) limits; and EMI filter design. In addition, the experiments use a resistive load to emulate the AC side, and grid-connected tests are left for future work.

The remainder of this article is structured as follows. Section II derives the current-fed DAB operation and characteristics under all modes. Section III analyzes the principle of active power decoupling and details the corresponding control variables. Section IV presents the hardware parameter design and multi-layer optimization process, covering both control variable optimization and hardware parameter optimization. Section V introduces the experimental prototype and provides results that validate the effectiveness of the proposed control and optimization strategy. Finally, Section VI concludes the article.

## II. OPERATION OF CURRENT-FED SINGLE-STAGE MICROINVERTER

### *A. Topology*

The single stage microinverter topology is illustrated in Fig. 1. On the DC side, $V_{\mathrm{in}}$ denotes the DC voltage derived from the PV panel after MPPT. The primary side utilizes a current-fed DAB converter. It integrates an interleaved boost converter into the primary-side full-bridge network, where $L_{\mathrm{g1}}$ and $L_{\mathrm{g2}}$ represent the boost inductors and $C_{\mathrm{p}}$ serves as the clamping capacitor. $S_1$-$S_4$ constitute a full bridge circuit that converts the DC input into a high-frequency AC voltage, designated as $V_{\mathrm{AB}}$. The amplitude of $V_{\mathrm{AB}}$ is boosted to a higher value, and this voltage is then transferred through a high-frequency transformer with turns ratio of 1:$N$.

On the secondary side, a half-bridge matrix converter is employed. $V_{\mathrm{CD}}$ represents the AC side transformer voltage. The switch pairs ($S_{\mathrm{5a}}$, $S_{\mathrm{5b}}$), ($S_{\mathrm{6a}}$, $S_{\mathrm{6b}}$) are configured as two bidirectional switches. $V_{\mathrm{AC}}$ denotes the AC output voltage.

The primary side switches $S_1$-$S_4$ and secondary side switches $S_5$-$S_6$ collectively form a DAB converter. In this configuration, $L_{\mathrm{m}}$ represents the transformer magnetizing inductance, while $L_{\mathrm{k}}$ denotes the transformer leakage inductance. The power flow and regulation are controlled by both primary side duty cycle $d_{\mathrm{p}}$ and the phase shift angle $\varphi$ between the primary and secondary transformer voltages.

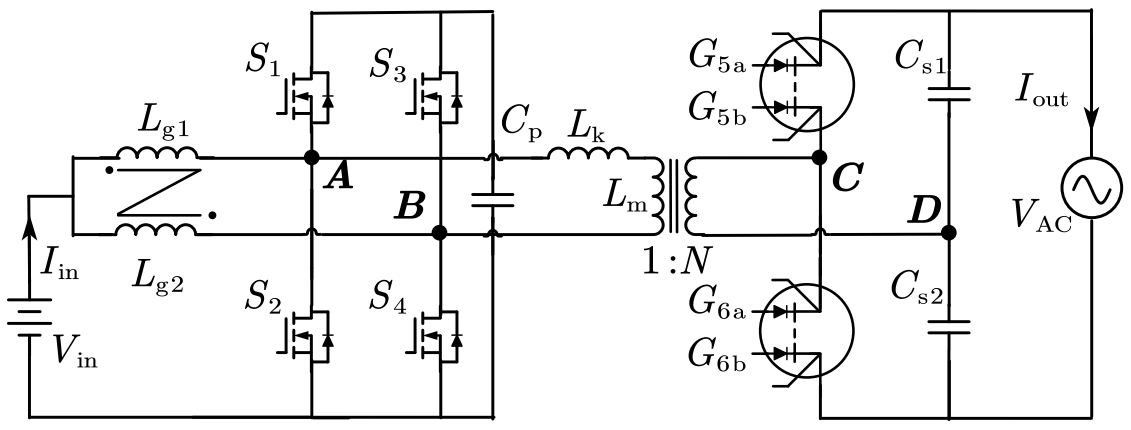

Fig. 1 Current-fed single stage microinverter topology.

On the primary side, $S_1$ and $S_2$, as well as $S_3$ and $S_4$ operate in complementary pairs while $S_1$ and $S_3$ have a $180^{\mathrm{o}}$ phase shift. On the secondary side, the half-bridge matrix converter operates at a fixed duty cycle of 0.5. During the positive half cycle where both output voltage and current are positive, $S_{\mathrm{5b}}$ and $S_{\mathrm{6b}}$ are always on, while $S_{\mathrm{5a}}$ and $S_{\mathrm{6a}}$ operate as complementary switches at 0.5 duty cycle. In this interval, $S_{\mathrm{5a}}$ has a phase shift relative to $S_1$. Conversely, during the negative half cycle where both output voltage and current are negative, $S_{\mathrm{5a}}$ and $S_{\mathrm{6a}}$ are always on, while $S_{\mathrm{5b}}$ and $S_{\mathrm{6b}}$ switch complementarily at 0.5 duty cycle. Here $S_{\mathrm{5b}}$ has a phase shift relative to $S_1$.

### *B. DAB Operation Modes*

With $d_{\mathrm{p}}$ ranging from 0 to 1, $\varphi$ from 0 to 0.25, and $d_{\mathrm{s}}$ fixed at 0.5, four operating modes can be identified shown in Fig. 2.

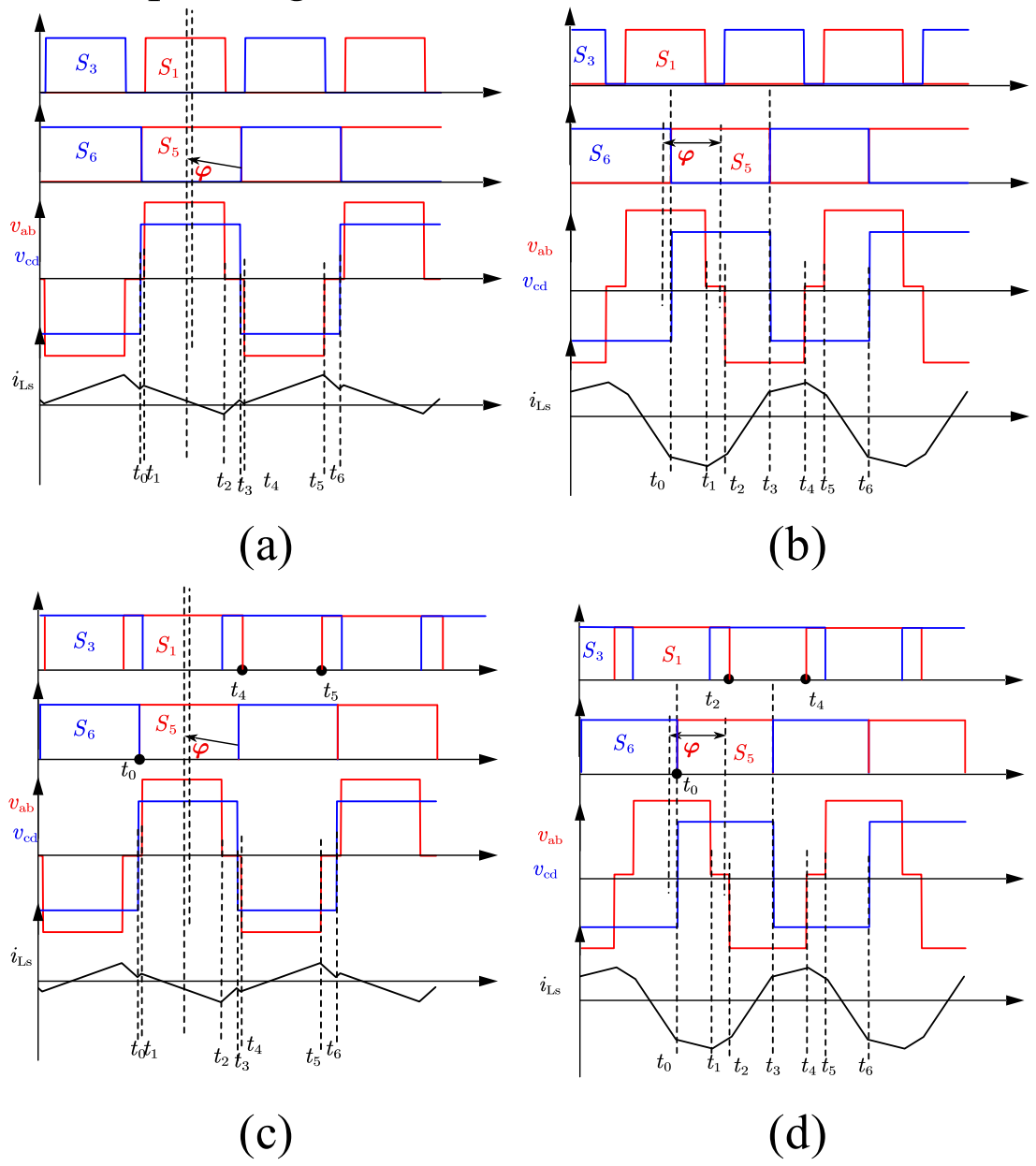

Fig. 2 DAB operating modes.

For mode 1 and mode 2 in Fig. 2(a) and (b), both modes hold that $d_{\mathrm{p}}<0.5$. The operational boundary is defined as:

$$\varphi = \frac{1}{4} - \frac{d_{\mathrm{p}}}{2} \tag{1}$$

When $\varphi$ is less than (1), the system operates in mode 1 in Fig. 3, with its key corresponding waveforms illustrated in Fig. 2(a). Conversely, when $\varphi$ is larger than (1), the system will operate in mode 2 in Fig. 3, and the operational waveforms are depicted in Fig. 2(b).

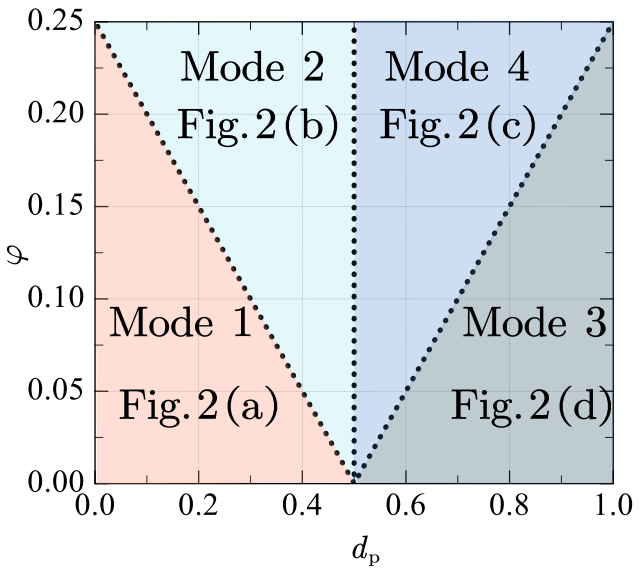

Fig. 3 Operating modes division in DAB.

For mode 3 and mode 4 in Fig. 2(c) and (d), both modes hold that $d_{\mathrm{p}}>0.5$. The operational boundary is defined as:

$$\varphi = \frac{d_{\mathrm{p}}}{2} - \frac{1}{4} \tag{2}$$

When $\varphi$ is less than (2), the system will operate in mode 3 in Fig. 3, with its key corresponding waveforms illustrated in Fig. 2(c). When $\varphi$ is larger than (2), the system will operate in mode 4 in Fig. 3, and the operational waveforms are depicted in Fig. 2(d).

### *C. Transformer Current of Four Modes*

Throughout the AC cycle, both $d_{\mathrm{p}}$ and $\varphi$ vary continuously. Consequently, all four modes in Fig. 2 and Fig. 3 will be used during operation. Therefore, a comprehensive evaluation of all four modes must be conducted, specifically focusing on the high-frequency transformer current and its RMS value. The transformer current is part of the ZVS current and detailed ZVS analysis will be conducted in Section IV.

To evaluate the ZVS conditions, the device switching transitions must be assessed. On the secondary side, $S_{5\mathrm{a}}$-$S_{5\mathrm{b}}$, $S_{6\mathrm{a}}$-$S_{6\mathrm{b}}$ operate symmetrically during the positive and negative half cycles of the grid voltage. Consequently, the secondary side ZVS evaluation can be limited to $S_{5\mathrm{a}}$ and $S_{6\mathrm{a}}$. Furthermore, since $d_{\mathrm{s}}$ is fixed at 0.5, ZVS constraints for $S_{5\mathrm{a}}$ and $S_{6\mathrm{a}}$ are identical, effectively reducing AC side analysis to a single device $S_{5\mathrm{a}}$. On the primary side, $S_1$, $S_2$ and $S_3$, $S_4$ are complementary pairs, so ZVS evaluation can be restricted to $S_1$ and $S_2$.

To determine the ZVS current, a time-domain analysis is conducted to calculate the instantaneous transformer current [18]. By applying Faraday’s law of induction, the current flowing through $L_{\mathrm{k}}$ can be expressed as:

$$\frac{di_{\mathrm{Lk}}}{dt} = \frac{V_{\mathrm{AB}} - V_{\mathrm{CD}}}{L_{\mathrm{k}}} \tag{3}$$

Due to the symmetry in Fig. 2, $i_{\mathrm{Lk}}(t_0)+i_{\mathrm{Lk}}(t_3)=0$, the instantaneous current values at all switching transitions can be analytically determined. Across all four operating modes in Fig. 2, the currents at the turn-on instants of $S_1$, $S_2$ and $S_5$, $I_{\mathrm{s1t}}$, $I_{\mathrm{s2t}}$ and $I_{\mathrm{s5t}}$ can be calculated and summarized in TABLE II.

Following the derivation of these time-domain current expressions, the RMS currents of the four modes are calculated and summarized in TABLE I.

TABLE I
TRANSFORMER RMS CURRENT UNDER FOUR MODES

| Mode | RMS Current Value |
| --- | --- |
| 1 | $\frac{T_{\mathrm{s}}}{L_{\mathrm{k}}}\sqrt{\frac{d_{\mathrm{p}}^2 V_{\mathrm{AB}}^2}{4} + d_{\mathrm{p}}\left(2\varphi^2 - \frac{1}{8}\right)V_{\mathrm{AB}}V_{\mathrm{CD}} + \frac{V_{\mathrm{CD}}^2}{48} - \frac{d_{\mathrm{p}}^3 V_{\mathrm{AB}}(2V_{\mathrm{AB}} - V_{\mathrm{CD}})}{6}}$ |
| 2 | $\frac{T_{\mathrm{s}}}{L_{\mathrm{k}}}\sqrt{\begin{aligned}&-\frac{V_{\mathrm{AB}}^2 d_{\mathrm{p}}^3}{3} - \frac{4V_{\mathrm{AB}}V_{\mathrm{CD}}\varphi^3}{3} + \frac{V_{\mathrm{AB}}d_{\mathrm{p}}^2}{4}(V_{\mathrm{AB}} + V_{\mathrm{CD}}) + V_{\mathrm{AB}}V_{\mathrm{CD}}\varphi^2 \\ &-\frac{V_{\mathrm{AB}}V_{\mathrm{CD}}(d_{\mathrm{p}} + \varphi)}{4} + \frac{V_{\mathrm{AB}}V_{\mathrm{CD}} + V_{\mathrm{CD}}^2}{48} + V_{\mathrm{AB}}V_{\mathrm{CD}}(1 - d_{\mathrm{p}})d_{\mathrm{p}}\varphi\end{aligned}}$ |
| 3 | $\frac{T_{\mathrm{s}}}{L_{\mathrm{k}}}\sqrt{\begin{aligned}&\frac{(1 - d_{\mathrm{p}})^2 V_{\mathrm{AB}}^2}{4} + (1 - d_{\mathrm{p}})\left(2\varphi^2 - \frac{1}{8}\right)V_{\mathrm{AB}}V_{\mathrm{CD}} \\ &+ \frac{V_{\mathrm{CD}}^2}{48} - \frac{(1 - d_{\mathrm{p}})^3 V_{\mathrm{AB}}(2V_{\mathrm{AB}} - V_{\mathrm{CD}})}{6}\end{aligned}}$ |
| 4 | $\frac{T_{\mathrm{s}}}{L_{\mathrm{k}}}\sqrt{\begin{aligned}&\frac{V_{\mathrm{AB}}^2(1 - d_{\mathrm{p}})^2}{4} - \frac{V_{\mathrm{AB}}^2(1 - d_{\mathrm{p}})^3}{3} + V_{\mathrm{AB}}V_{\mathrm{CD}}d_{\mathrm{p}}(1 - d_{\mathrm{p}})\varphi + \\ &\frac{V_{\mathrm{AB}}V_{\mathrm{CD}}(d_{\mathrm{p}}^2 + d_{\mathrm{p}} - 1 - \varphi - \varphi^3)}{4} + \frac{V_{\mathrm{AB}}V_{\mathrm{CD}} + V_{\mathrm{CD}}^2}{48} + V_{\mathrm{AB}}V_{\mathrm{CD}}\varphi^2\end{aligned}}$ |

## III. DC/AC OPERATION WITH POWER DECOUPLING PRINCIPLE

The single stage microinverter topology with APD operates under a dual-objective control framework. The first objective is to produce the desired sinusoidal AC output current, and the second is to buffer the double line frequency power ripple to achieve APD.

### *A. AC output Requirement*

Over an AC cycle, the output voltage corresponds to the grid voltage and follows the sinusoidal trajectory. Similarly, the output current must be regulated to follow a sinusoidal shape.

The instantaneous AC output voltage $V_{\mathrm{AC}}(t)$ is illustrated as the red curve in Fig. 4:

$$V_{\mathrm{AC}}(t) = V_{\mathrm{ACmax}}\sin(\omega_{\mathrm{g}}t) \tag{4}$$

Similarly, the instantaneous output current $I_{\mathrm{AC}}(t)$ is represented by the blue curve in Fig. 4:

$$I_{\mathrm{AC}}(t) = I_{\mathrm{ACmax}}\sin(\omega_{\mathrm{g}}t) \tag{5}$$

The instantaneous power $P_{\mathrm{AC}}(t)$, calculated as the product of the instantaneous output voltage and current, is depicted as the pink curve in Fig. 4:

$$P_{\mathrm{AC}}(t) = \frac{V_{\mathrm{ACmax}}I_{\mathrm{ACmax}}}{2}[1 - \cos(2\omega_{\mathrm{g}}t)] \tag{6}$$

For mode 1 operation in Fig. 2(a), the transferred power is calculated as follows:

TABLE II
ZVS CURRENT CONTRIBUTED BY TRANSFORMER

| Mode | 1 | 2 | 3 | 4 |
| --- | --- | --- | --- | --- |
| $S_1$ | $\frac{T_{\mathrm{s}}(0.5d_{\mathrm{p}}V_{\mathrm{CD}} - 0.5d_{\mathrm{p}}V_{\mathrm{AB}} + \varphi V_{\mathrm{CD}})}{L_{\mathrm{k}}}$ | $\frac{T_{s}(0.5V_{\mathrm{CD}} - \varphi V_{\mathrm{CD}} - 0.5d_{\mathrm{p}}V_{\mathrm{AB}} - 0.5d_{\mathrm{p}}V_{\mathrm{CD}})}{L_{\mathrm{k}}}$ | $\frac{T_{\mathrm{s}}(0.5(1 - d_{\mathrm{p}})V_{\mathrm{CD}} - 0.5(1 - d_{\mathrm{p}})V_{\mathrm{AB}} - \varphi V_{\mathrm{CD}})}{L_{\mathrm{k}}}$ | $\frac{-T_{\mathrm{s}}(0.5(1 - d_{\mathrm{p}})V_{\mathrm{AB}} - 0.5(1 - d_{\mathrm{p}})V_{\mathrm{CD}} + \varphi V_{\mathrm{CD}})}{L_{\mathrm{k}}}$ |
| $S_2$ | $\frac{T_{\mathrm{s}}(-0.5d_{\mathrm{p}}V_{\mathrm{CD}} + 0.5d_{\mathrm{p}}V_{\mathrm{AB}} + \varphi V_{\mathrm{CD}})}{L_{\mathrm{k}}}$ | $\frac{\mathrm{T}_{s}(0.5d_{\mathrm{p}}V_{\mathrm{AB}} - 0.5d_{\mathrm{p}}V_{\mathrm{CD}} + \varphi V_{\mathrm{CD}})}{L_{\mathrm{k}}}$ | $\frac{T_{\mathrm{s}}(0.5(1 - d_{\mathrm{p}})V_{\mathrm{AB}} - \varphi V_{\mathrm{CD}} - 0.5(1 - d_{\mathrm{p}})V_{\mathrm{CD}})}{L_{\mathrm{k}}}$ | $\frac{T_{\mathrm{s}}(0.5(1 - d_{\mathrm{p}})V_{\mathrm{AB}} + 0.5(1 - d_{\mathrm{p}})V_{\mathrm{CD}} - 0.5V_{\mathrm{CD}} + \varphi V_{\mathrm{CD}})}{L_{\mathrm{k}}}$ |
| $S_5$ | $\frac{T_{\mathrm{s}}(-0.5d_{\mathrm{p}}V_{\mathrm{AB}} + 0.25V_{\mathrm{CD}})}{L_{\mathrm{k}}}$ | $\frac{T_{\mathrm{s}}(-0.25V_{\mathrm{AB}} + 0.25V_{\mathrm{CD}} + \varphi V_{\mathrm{AB}})}{L_{\mathrm{k}}}$ | $\frac{T_{\mathrm{s}}(-0.5(1 - d_{\mathrm{p}})V_{\mathrm{AB}} + 0.25V_{\mathrm{CD}})}{L_{\mathrm{k}}}$ | $\frac{T_{\mathrm{s}}(-0.25V_{\mathrm{AB}} + 0.25V_{\mathrm{CD}} + \varphi V_{\mathrm{AB}})}{L_{\mathrm{k}}}$ |

$$P = \frac{2d_{\mathrm{p}}\varphi T_{\mathrm{s}} V_{\mathrm{in}} V_{\mathrm{CD}}}{L_{\mathrm{k}}} \tag{7}$$

where $V_{\mathrm{in}}$ is the input voltage and $V_{\mathrm{CD}}$ is the secondary side voltage referred to the primary side. To satisfy the power transfer constraint, the instantaneous transfer power must dynamically match the AC output power. Similar operation can be conducted and results are summarized in TABLE III.

TABLE III
OUTPUT POWER UNDER FOUR MODES

| Mode | Output power |
| --- | --- |
| 1 | $\frac{2d_{\mathrm{p}}\varphi T_{\mathrm{s}} V_{\mathrm{in}} V_{\mathrm{CD}}}{L_{\mathrm{k}}}$ |
| 2 | $\frac{(4d_{\mathrm{p}} - 4d_{\mathrm{p}}^2 - 16\varphi^2 - 1 + 8\varphi) T_{\mathrm{s}} V_{\mathrm{AB}} V_{\mathrm{CD}}}{8L_{\mathrm{k}}}$ |
| 3 | $\frac{2(1 - d_{\mathrm{p}})\varphi T_{\mathrm{s}} V_{\mathrm{in}} V_{\mathrm{CD}}}{L_{\mathrm{k}}}$ |
| 4 | $\frac{(4d_{\mathrm{p}} - 4d_{\mathrm{p}}^2 - 16\varphi^2 - 1 + 8\varphi) T_{\mathrm{s}} V_{\mathrm{AB}} V_{\mathrm{CD}}}{8L_{\mathrm{k}}}$ |

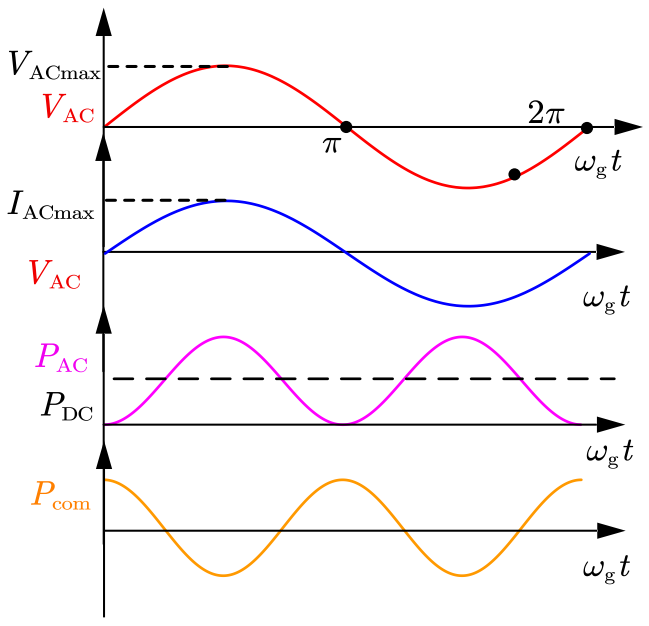

Fig. 4. Single stage output waveforms.

## *B. Active Power Decoupling*

In Fig. 4, $P_{\mathrm{com}}(t)$ is the difference between $P_{\mathrm{DC}}$ and $P_{\mathrm{AC}}$; it represents the instantaneous power imbalance inherent in single stage conversion and is shown as the yellow curve in Fig. 4. Based on the pulsating power in Fig. 4, the instantaneous energy ripple required to be buffered can be analytically calculated as follows:

$$E = \int_{t_0}^{t} P_{\mathrm{AC}} \cos(2\omega_{\mathrm{g}}\tau) d\tau = \frac{P_{\mathrm{AC}}}{2\omega_{\mathrm{g}}} \sin(2\omega_{\mathrm{g}} t) \tag{8}$$

Traditionally, a larger input decoupling capacitor is employed across the PV panels to buffer this double line frequency energy ripple. However, because the allowable voltage ripple must be kept strictly minimal to maintain optimal MPPT efficiency, a capacitance around 10 mF is typically required[19], [20], [21]. Consequently, this penalizes the overall system power density and increases hardware volume.

To overcome this limitation, the current-fed topology shown in Fig. 1 leverages the DC side interleaved boost converter as an active alternative. By dynamically regulating $d_{\mathrm{p}}$, the voltage across clamping capacitor $C_{\mathrm{p}}$ can be modulated over the grid cycle. This targeted voltage variation transforms $C_{\mathrm{p}}$ into an active energy storage component capable of mitigating the double line frequency power ripple. The instantaneous energy stored within this clamping capacitor can be analytically expressed as:

$$E = \int_{t_0}^{t} U_{\mathrm{cp}} I_{\mathrm{cp}} d\tau = \frac{C_{\mathrm{p}}}{2} [U_{\mathrm{cp}}^2(t) - U_{\mathrm{cp}}^2(t_0)] \tag{9}$$

where $U_{\mathrm{cp}}(t)$ denotes the instantaneous $C_{\mathrm{p}}$ voltage.

To achieve APD, the instantaneous energy stored in $C_{\mathrm{p}}$ must equal the double line frequency energy. Consequently, the voltage across $C_{\mathrm{p}}$ is expressed as:

$$U_{\mathrm{cp}}(t) = \sqrt{\frac{P_{\mathrm{AC}}}{\omega_{\mathrm{g}} C_{\mathrm{p}}} \sin(2\omega_{\mathrm{g}} t) + U_{\mathrm{cp}}^2(t_0)} \tag{10}$$

Specifically, the instantaneous $U_{\mathrm{cp}}(t)$ reaches its peak value when the phase angle is $\pi/2$:

$$U_{\mathrm{cp}}\left(\frac{\pi}{2}\right) = U_{\mathrm{cpmax}} \tag{11}$$

Consequently, $U_{\mathrm{cp}}(t_0)$ can be derived as:

$$U_{\mathrm{cp}}(t_0) = \sqrt{U_{\mathrm{cpmax}}^2 - \frac{P_{\mathrm{AC}}}{\omega_{\mathrm{g}} C_{\mathrm{p}}}} \tag{12}$$

Using (12), the voltage across $C_{\mathrm{p}}$ can be derived as follows:

$$U_{\mathrm{cp}}(t) = \sqrt{\frac{P_{\mathrm{AC}}}{\omega_{\mathrm{g}} C_{\mathrm{p}}} \sin(2\omega_{\mathrm{g}} t) - \frac{P_{\mathrm{AC}}}{\omega_{\mathrm{g}} C_{\mathrm{p}}} + U_{\mathrm{cpmax}}^2} \tag{13}$$

The calculated $U_{\mathrm{cp}}$ for various $C_{\mathrm{p}}$ values is depicted in Fig. 5. When the output power $P_{\mathrm{AC}}$ changes, the $U_{\mathrm{cp}}$ trajectory changes accordingly.

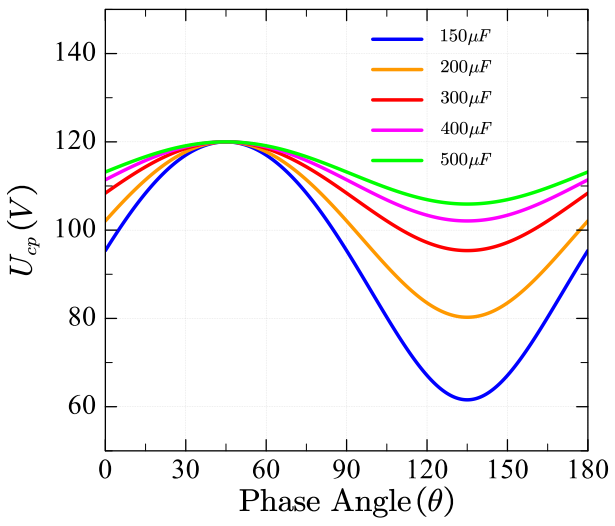

Fig. 5 Capacitor voltage under different $C_{\mathrm{p}}$ values.

From the volt-second balance of the boost inductors, the duty cycle of $S_1$ is derived as:

$$d_{\mathrm{p}}(t) = \frac{V_{\mathrm{in}}}{\sqrt{\frac{P_{\mathrm{AC}}}{\omega_{\mathrm{g}} C_{\mathrm{p}}} \sin(2\omega_{\mathrm{g}} t) - \frac{P_{\mathrm{AC}}}{\omega_{\mathrm{g}} C_{\mathrm{p}}} + U_{\mathrm{cpmax}}^2}} \tag{14}$$

The calculated $d_{\mathrm{p}}$ across different $C_{\mathrm{p}}$ values is plotted in Fig. 6. According to (13) and (14), the calculated $U_{\mathrm{cp}}(t)$ and $d_{\mathrm{p}}(t)$ are dependent on $C_{\mathrm{p}}$ and $U_{\mathrm{cpmax}}$. It is worth noting that the APD function is only dependent on $d_{\mathrm{p}}$ and independent of phase shift $\varphi$.

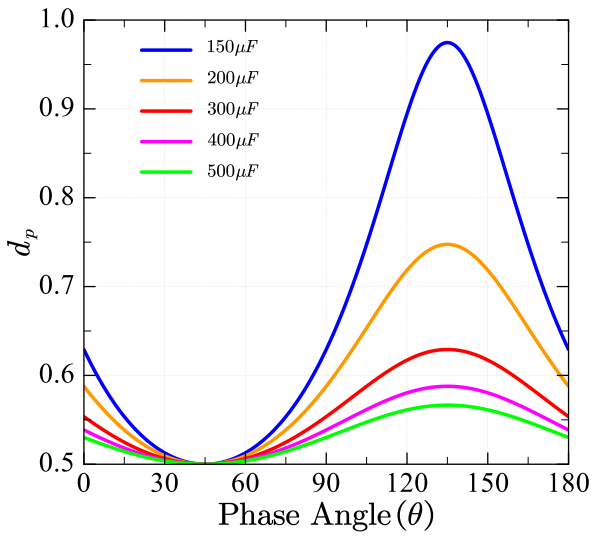

Fig. 6 $d_{\mathrm{p}}$ under different $C_{\mathrm{p}}$ values.

## *C. Phase Shift Calculation*

For mode 1 operation in Fig. 2(a), the instantaneous transfer power is calculated as follows:

$$P = \frac{2d_{\mathrm{p}}\varphi T_{\mathrm{s}}V_{\mathrm{in}}V_{\mathrm{CD}}}{L_{\mathrm{k}}} \tag{15}$$

where $V_{\mathrm{in}}$ is the input voltage and $V_{\mathrm{CD}}$ is the secondary side voltage referred to the primary side. To satisfy the power transfer constraint, the transfer power must dynamically match AC output power defined in (6). Therefore, $\varphi$ should satisfy:

$$\varphi = \frac{NL_{\mathrm{k}}I_{\mathrm{outmax}}\sin(\omega_{\mathrm{g}}t)}{2V_{\mathrm{in}}T_{\mathrm{s}}} \tag{16}$$

Similarly, the analytical power transfer expressions for all four operating modes are derived and summarized in TABLE IV and plotted in Fig. 9(a). According to TABLE IV, $\varphi$ is dependent on $N$, $L_{\mathrm{k}}$, $C_{\mathrm{p}}$ and $U_{\mathrm{cpmax}}$. Therefore, the AC output depends on both $d_{\mathrm{p}}$ and $\varphi$.

TABLE IV
PHASE SHIFT UNDER FOUR MODES

| Mode | Phase shift equation |
| --- | --- |
| 1 | $\frac{NL_{\mathrm{k}}I_{\mathrm{outmax}}\sin(\omega_{\mathrm{g}}t)}{2V_{\mathrm{in}}T_{\mathrm{s}}}$ |
| 2 | $\frac{1-\sqrt{\frac{4T_{s}V_{\mathrm{in}}-8NL_{\mathrm{k}}I_{\mathrm{outmax}}\sin(\omega_{\mathrm{g}}t)}{T_{s}\sqrt{\frac{P_{\mathrm{ac}}}{\omega_{\mathrm{g}}C_{\mathrm{p}}}\sin(2\omega_{\mathrm{g}}t)-\frac{P_{\mathrm{ac}}}{\omega_{\mathrm{g}}C_{\mathrm{p}}}+U_{\mathrm{cpmax}}^{2}}}-\frac{4V_{\mathrm{in}}^{2}}{\frac{P_{\mathrm{ac}}}{\omega_{\mathrm{g}}C_{\mathrm{p}}}\sin(2\omega_{\mathrm{g}}t)-\frac{P_{\mathrm{ac}}}{\omega_{\mathrm{g}}C_{\mathrm{p}}}+U_{\mathrm{cpmax}}^{2}}}}{4}$ |
| 3 | $\frac{NL_{\mathrm{k}}I_{\mathrm{outmax}}\sin(\omega_{\mathrm{g}}t)}{2T_{s}\left(\sqrt{\frac{P_{\mathrm{ac}}}{\omega_{\mathrm{g}}C_{\mathrm{p}}}\sin(2\omega_{\mathrm{g}}t)-\frac{P_{\mathrm{ac}}}{\omega_{\mathrm{g}}C_{\mathrm{p}}}+U_{\mathrm{cpmax}}^{2}}-V_{\mathrm{in}}\right)}$ |
| 4 | $\frac{1-\sqrt{\frac{4T_{s}V_{\mathrm{in}}-8NL_{\mathrm{k}}I_{\mathrm{outmax}}\sin(\omega_{\mathrm{g}}t)}{T_{s}\sqrt{\frac{P_{\mathrm{ac}}}{\omega_{\mathrm{g}}C_{\mathrm{p}}}\sin(2\omega_{\mathrm{g}}t)-\frac{P_{\mathrm{ac}}}{\omega_{\mathrm{g}}C_{\mathrm{p}}}+U_{\mathrm{cpmax}}^{2}}}-\frac{4V_{\mathrm{in}}^{2}}{\frac{P_{\mathrm{ac}}}{\omega_{\mathrm{g}}C_{\mathrm{p}}}\sin(2\omega_{\mathrm{g}}t)-\frac{P_{\mathrm{ac}}}{\omega_{\mathrm{g}}C_{\mathrm{p}}}+U_{\mathrm{cpmax}}^{2}}}}{4}$ |

## IV. SYSTEM PARAMETERS OPTIMIZATION

The system parameters for optimization are defined as follows: the input voltage $V_{\mathrm{in}}$, supplied by the PV panels, ranges from 40 V to 60 V. The maximum grid-connected output voltage $V_{\mathrm{ACmax}}$ is 120 Vrms, with a nominal output power of 300 W. The switching frequency $f_{\mathrm{s}}$ is fixed at 200 kHz.

### *A. $C_{\mathrm{p}}$ Constraints*

As shown in (14), the power decoupling process depends solely on $d_{\mathrm{p}}$. Conversely, as indicated in TABLE IV, the transfer power depends on both $d_{\mathrm{p}}$ and $\varphi$. Consequently, power decoupling and power transfer can be controlled independently: dp is first determined by the APD requirement, and φ is then solved to satisfy the power transfer requirement.

#### *1) Active Power Decoupling Constraint*

To ensure continuous boost operation, $U_{\mathrm{cp}}(t)$ must remain greater than $V_{\mathrm{in}}$, yielding the following constraint:

$$C_{\mathrm{p}} > \frac{P_{\mathrm{AC}}}{\omega_{\mathrm{g}}C_{\mathrm{p}}(U_{\mathrm{cpmax}}^{2}-V_{\mathrm{in}}^{2})} \tag{17}$$

#### *2) Power Transfer Constraint*

Once $d_{\mathrm{p}}$ is determined to satisfy the power decoupling function, $\varphi$ can be calculated to ensure the sinusoidal output.

If $d_{\mathrm{p}}>0.5$, the system operates under mode 3 and mode 4 in Fig. 2(c) and (d). By substituting (2) into the power equations in TABLE IV, the boundary power for mode 3 and mode 4 is represented as:

$$P = \frac{2(1-d_{\mathrm{p}})\left(\frac{d_{\mathrm{p}}}{2}-0.25\right)T_{s}\frac{V_{\mathrm{in}}}{d_{\mathrm{p}}}V_{\mathrm{ACmax}}\sin(\omega_{\mathrm{g}}t)}{NL_{\mathrm{k}}} \tag{18}$$

If $d_{\mathrm{p}}<0.5$, the system operates under mode 1 and mode 2 in Fig. 2(a) and (b). By substituting (1) into the power equation in TABLE IV, the boundary power for mode 1 and mode 2 is represented as:

$$P = \frac{2d_{\mathrm{p}}\left(0.25-\frac{d_{\mathrm{p}}}{2}\right)T_{\mathrm{s}}\frac{V_{\mathrm{in}}}{d_{\mathrm{p}}}V_{\mathrm{ACmax}}\sin(\omega_{\mathrm{g}}t)}{NL_{\mathrm{k}}} \tag{19}$$

Consequently, for a given $d_{\mathrm{p}}$ at any phase angle, the boundary power must be calculated to determine the specific operating mode. Once the mode is identified, the exact value of $\varphi$ can be calculated.

Regarding system constraints, the power decoupling requirement is prioritized. Because the DAB converter achieves its theoretical maximum power transfer limit at $\varphi=0.25$, each $d_{\mathrm{p}}$ value defined by power decoupling function in Fig. 6 yields a corresponding maximum transferred power:

$$P_{\mathrm{max}} = \frac{\left(1-\frac{V_{\mathrm{in}}}{\sqrt{\frac{P_{\mathrm{AC}}}{\omega_{\mathrm{g}}C_{\mathrm{p}}}\sin(2\omega_{\mathrm{g}}t)-\frac{P_{\mathrm{AC}}}{\omega_{\mathrm{g}}C_{\mathrm{p}}}+U_{\mathrm{cpmax}}^{2}}}\right)T_{\mathrm{s}}V_{\mathrm{in}}V_{\mathrm{ACmax}}\sin(\omega_{\mathrm{g}}t)}{2NL_{\mathrm{k}}} \tag{20}$$

The transfer power at specific phase angles is illustrated in (6). To guarantee stable operation across the entire cycle, the maximum transfer power $P_{\mathrm{max}}$ must exceed the actual transfer power:

$$P_{\mathrm{max}} \geqslant I_{\mathrm{ACmax}}V_{\mathrm{ACmax}}\sin^{2}(\omega_{\mathrm{g}}t) \tag{21}$$

(21) leads to the following constraint:

$$1-\frac{2NL_{\mathrm{k}}I_{\mathrm{ACmax}}\sin(\omega_{\mathrm{g}}t)}{T_{\mathrm{s}}V_{\mathrm{in}}} \geqslant \frac{V_{\mathrm{in}}}{\sqrt{\frac{P_{\mathrm{AC}}}{\omega_{\mathrm{g}}C_{\mathrm{p}}}\sin(2\omega_{\mathrm{g}}t)-\frac{P_{\mathrm{AC}}}{\omega_{\mathrm{g}}C_{\mathrm{p}}}+U_{\mathrm{cpmax}}^{2}}} \tag{22}$$

The system must satisfy the following constraint:

$$C_{\mathrm{p}} > \frac{P_{\mathrm{DC}}}{\omega_{0}}\frac{\sin(2\omega_{\mathrm{g}}t)-1}{\frac{V_{\mathrm{in}}^{4}}{\left(V_{\mathrm{in}}-\frac{2NL_{\mathrm{k}}I_{\mathrm{ACmax}}\sin(\omega_{\mathrm{g}}t)}{T_{\mathrm{s}}}\right)^{2}}-U_{\mathrm{cpmax}}^{2}} \tag{23}$$

### *B. Constraint Discussion*

Two constraints are thus obtained: (17) is time-invariant, whereas (23) is time-varying. Based on (17) and (23), $C_{\mathrm{p}}$ boundary can be calculated and plotted as shown in Fig. 7. The dashed orange line represents the boundary $C_{\mathrm{p}}$ value and the actual $C_{\mathrm{p}}$ value must be selected larger than this boundary to satisfy both APD and AC output requirements.

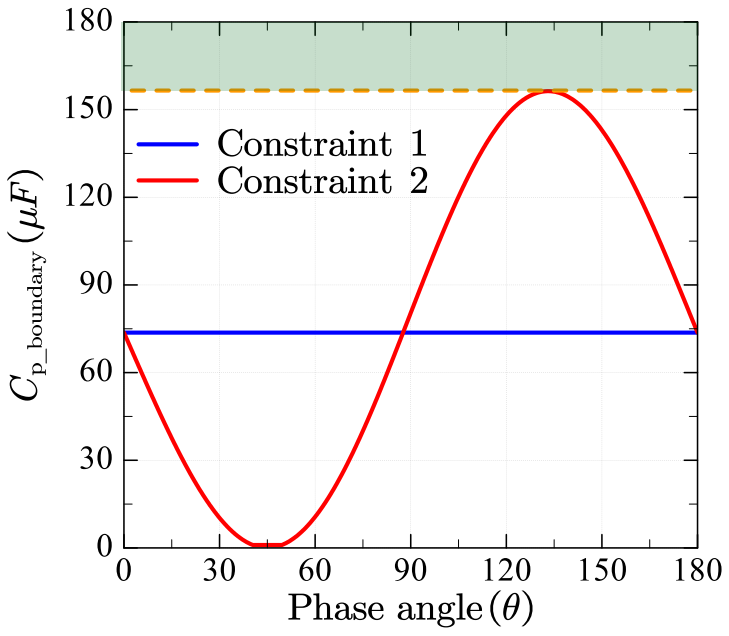

Fig. 7 $C_{\mathrm{p}}$ constraint.

Using the preceding derivation, the boundary $C_p$ for the given specifications is determined and illustrated in Fig. 8:

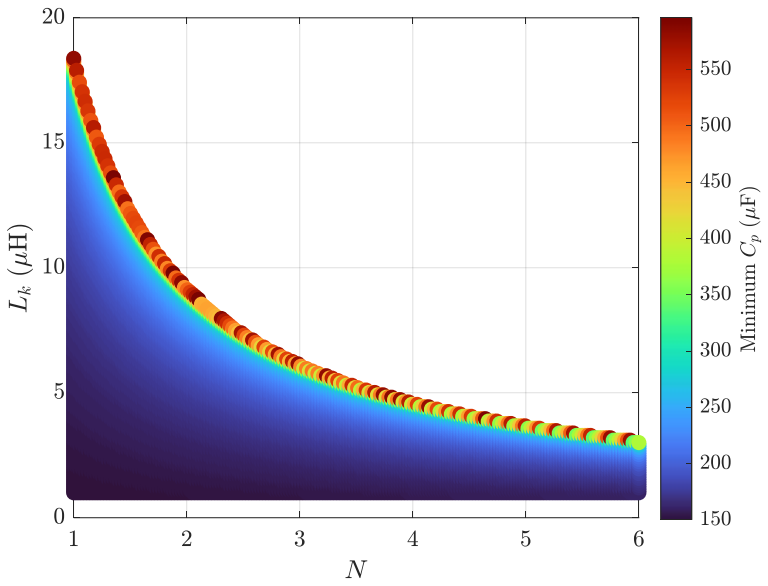

Fig. 8 Boundary $C_p$ value for different $N$ and $L_k$ combinations.

## C. $d_p$ and $\varphi$ determination process

Having established the feasible $N$ and $L_k$ combinations, the $d_p$ and $\varphi$ determination process can be carried out in the following six steps:

Step 1: Select a feasible $N$ and $L_k$ combination.

Step 2: Derive boundary $C_p$ value according to (17) and (23).

Step 3: Select $C_p$ value larger than the boundary $C_p$ value.

Step 4: Derive $d_p$ trajectory according to (14) for the APD requirement.

Step 5: Derive $d_p$ and $\varphi$ combination according to TABLE IV.

Step 6: Take the intersection of the two loci as the final $d_p$ and $\varphi$ combination.

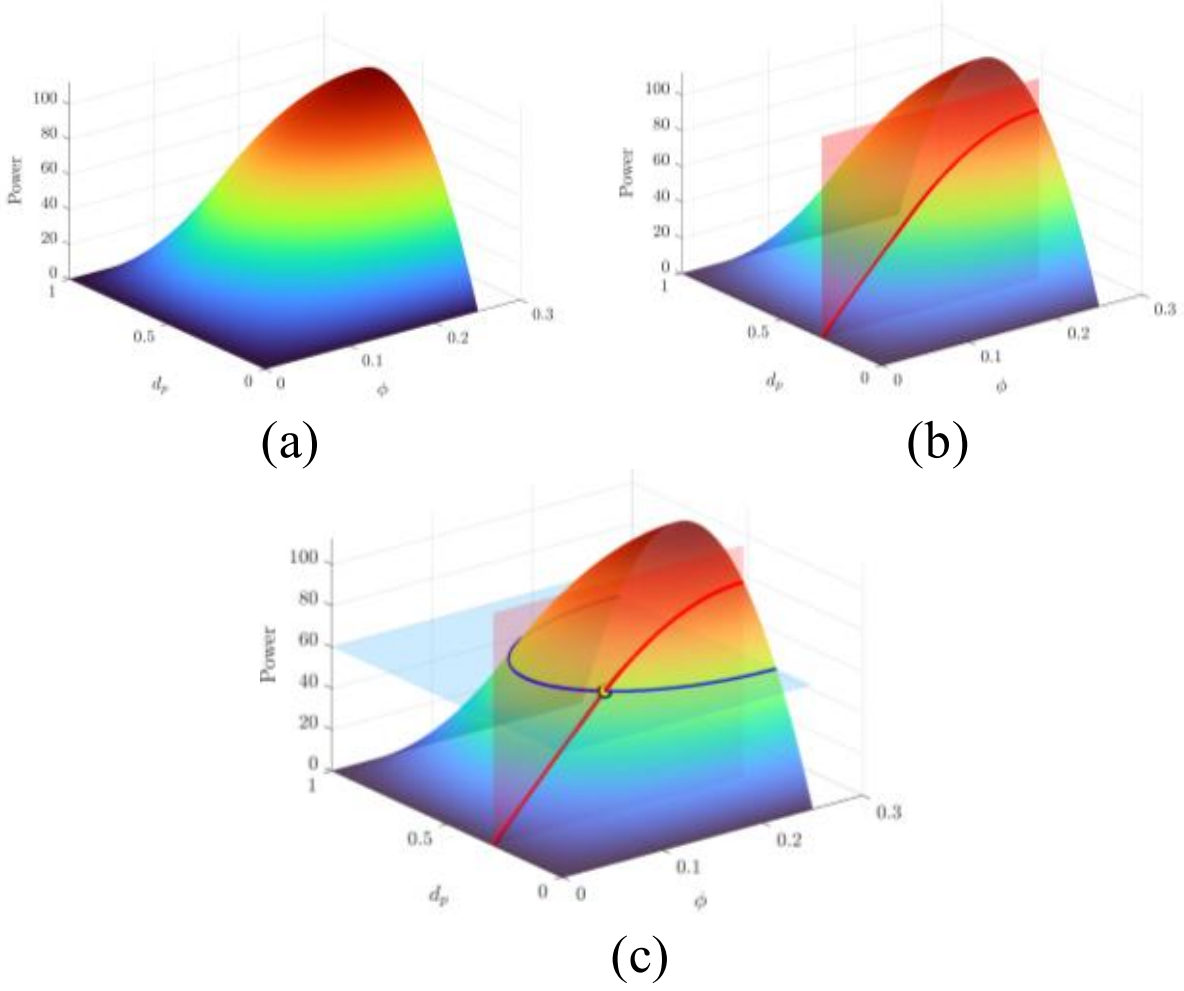

Fig. 9 (a) DAB output power under different $d_p$ and $\varphi$ (b) $d_p$ and $\varphi$ satisfying AC output requirement (c) $d_p$ and $\varphi$ satisfying AC output requirement and APD.

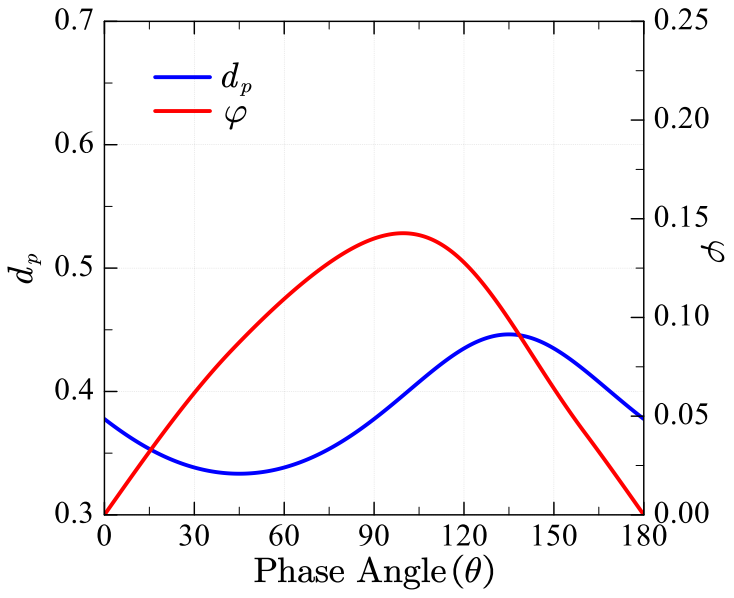

Fig. 10 $d_p$ and $\varphi$ across all phase angles.

According to the APD requirement, $d_p$ is obtained from (14) and shown as the red plane; its intersection with the power surface is the red curve in Fig. 9(b). After $d_p$ is selected, $\varphi$ can be determined by output power constraint. This constraint is shown as the blue plane, and the corresponding intersection is the blue curve in Fig. 9(c). The intersection of the red and blue curves gives the final $d_p$ and $\varphi$.

Repeating this procedure at every phase angle yields the $d_p$ and $\varphi$ trajectories over the grid cycle, plotted in Fig. 10 below:

## D. Optimization flowchart and objective

As discussed in Section II, two objectives must be satisfied: APD and AC output requirement. APD depends only on $d_p$, whereas the AC output depends on both $d_p$ and $\varphi$. $U_{cp}$, $d_p$ and $\varphi$ are functions of $N$, $L_k$, $C_p$ and $U_{cpmax}$. Additionally, the $C_p$ boundary is determined by $N$, $L_k$ and $U_{cpmax}$. Therefore, these four parameters fully determine the operating trajectories and losses, and they are selected as the optimization variables. To resolve this four-dimensional problem, a multi-layer optimization approach is adopted.

First, the ranges of the four variables $N$, $L_k$, $C_p$ and $U_{cpmax}$ are defined, as shown in Fig. 11. Since it is difficult to directly conduct optimization across all four variables simultaneously, the optimization is divided into three sequential steps:

Step 1: Under given $N$, $L_k$, and $U_{cpmax}$, we obtain the optimal $C_p$, shown in the purple box in Fig. 11. The feasible $C_p$ range is first derived, a parameter sweep of transformer RMS current, average turn-off current and $S_5$ ZVS percent is then conducted to get the optimal $C_p$ value.

Step 2: After obtaining the optimal $C_p$, the optimal $N$ and $L_k$ values are derived, as shown in the orange box in Fig. 11 under given $U_{cpmax}$, based on the three parameters.

Step 3: $U_{cpmax}$ is swept to find its optimal value, shown in the grey box in Fig. 11. Using the three current indicators, the total loss is evaluated at each $U_{cpmax}$.

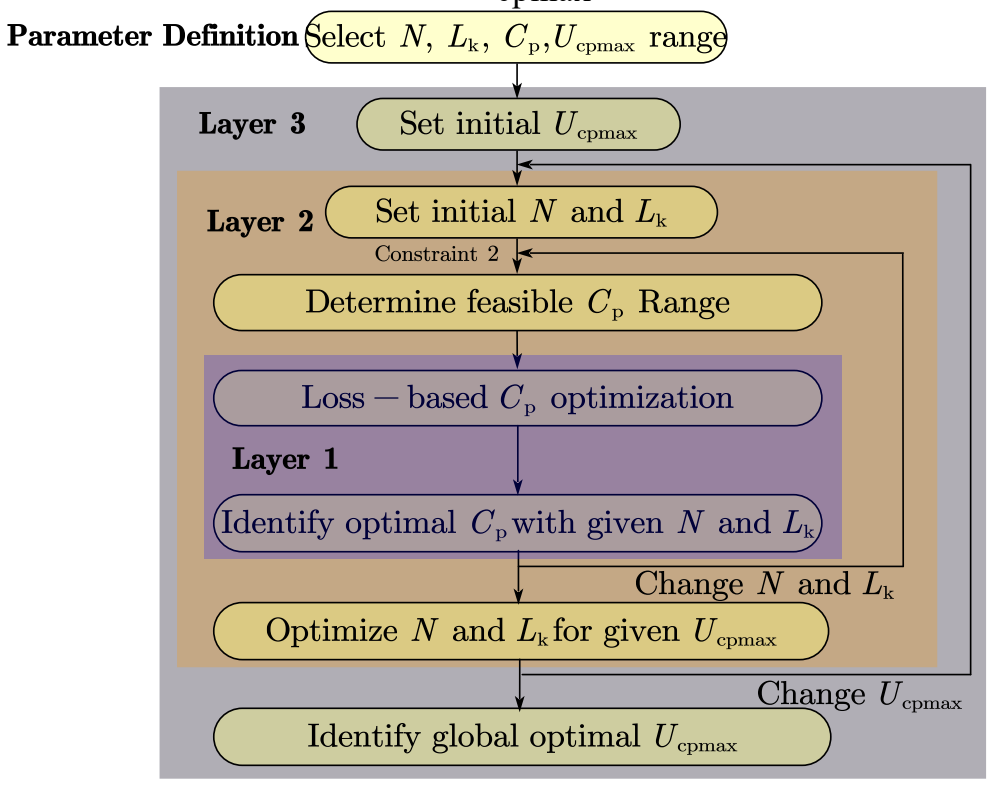

Fig. 11 Optimization flowchart.

The primary objective of this optimization framework is minimizing total power loss, which comprises conduction loss and switching loss. RMS current is utilized as the indicator of the conduction loss, while the average turn-on and turn-off currents are chosen as the indicator of the switching loss.

### 1) $C_p$ Optimization

For given $N$, $L_k$ and $U_{cpmax}$, optimal $C_p$ is selected to minimize the RMS current. Within a given grid cycle, RMS current can be derived as a function of the hardware parameters $N$ and $L_k$ and control variables $d_p$ and $\varphi$.

To illustrate this relationship, when the parameters are selected as $N=2$, $L_k=7\mu H$ and $C_p=200\mu F$, the duty cycle $d_p$ required for power decoupling is calculated via (14) and plotted across the grid cycle in Fig. 10. Following the determination of $d_p$, $\varphi$ is calculated using the analytical expressions in TABLE IV and plotted in Fig. 10.

Subsequently, the instantaneous transformer RMS current is calculated across all phase angles. For each operating point, the specific operating mode is first identified using $d_p$ and $\varphi$ trajectories in Fig. 3.

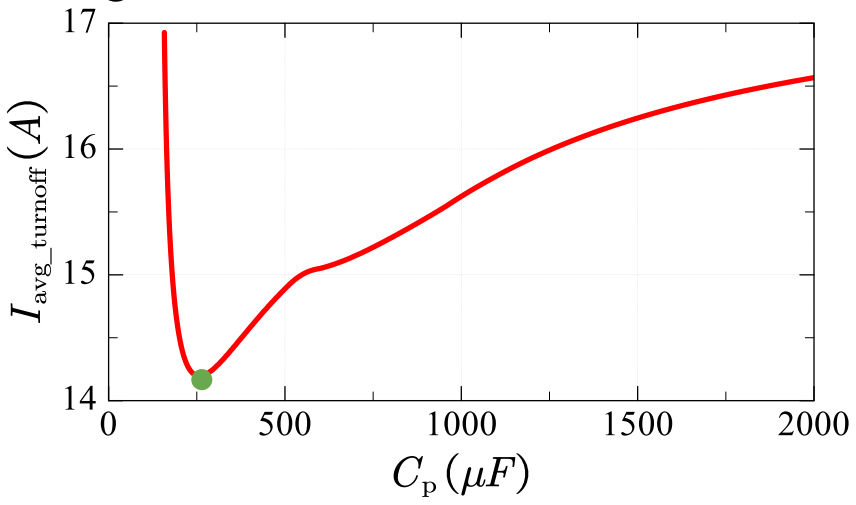

Fig. 12 RMS current sweeping under different $C_p$.

The instantaneous RMS current is then averaged over the grid cycle; this average corresponds to a single $C_p$ value. To determine the optimal $C_p$ value, a parametric sweep of the average RMS current versus feasible $C_p$ is performed, as illustrated in Fig. 12.

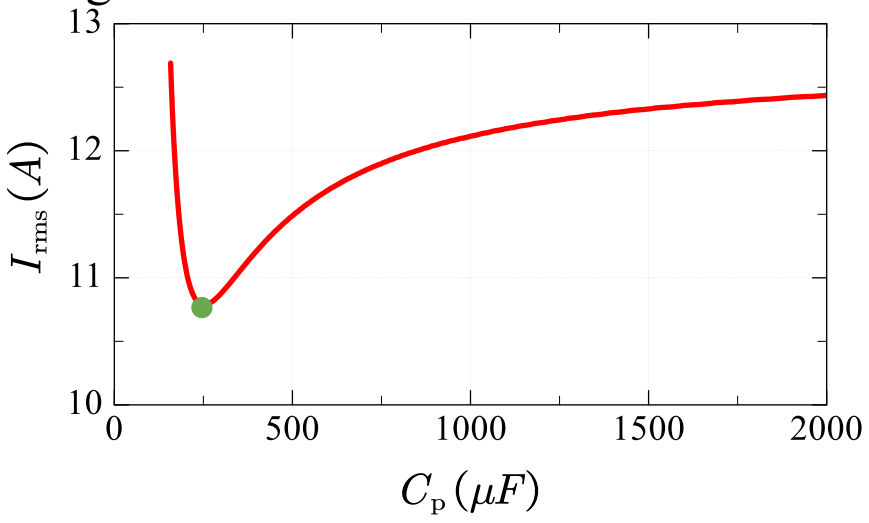

Fig. 13 Average turn-off current sweeping under different $C_p$.

### *2) ZVS discussion*

Following the determination of the hardware parameters, the ZVS performance of all six switches can be evaluated. The ZVS currents of the AC- and DC-side devices differ: the AC side device ZVS current is determined solely by the transformer current while the DC side device ZVS current is determined by the transformer current and inductor current. As detailed in the Appendix, this inductor current enhances the commutation process:

$$I_{s1} = I_{s1t} - I_{S1_coupleinductor} \tag{24}$$

$$I_{s2} = I_{s2t} - I_{S2_coupleinductor} \tag{25}$$

$$I_{s5} = I_{s5t} \tag{26}$$

Commonly used soft-switching criteria include energy-based ZVS and current-based ZVS. Energy-based ZVS is more accurate but requires a variable and sometimes relatively long dead time. Therefore, this design uses the current-based ZVS criterion with a fixed dead time, while accounting for the output charge $Q_{oss}$ of the switches. According to [22], a switching current larger than $\frac{2Q_{oss}}{t_d}$ is sufficient to achieve ZVS.

Fig. 14 shows the $Q_{oss}$ characteristics of the DC-side device EPC2305 and the AC-side device NV6428 from their datasheets. Because the primary-side drain-source voltage is below 120 V, $Q_{oss}$ is approximately 140 nC. For the AC-side devices, whose drain-source voltage is below 200 V, $Q_{oss}$ is below 70 nC. With the dead time set to 100 ns, the minimum ZVS current is therefore approximately 3 A for the primary-side devices and 1.5 A for the secondary-side devices.

$$\begin{aligned} &S_1: I_{s1t}(t) - I_{S1_coupleinductor}(t) < -3A \\ &S_2: I_{s2t}(t) - I_{S2_coupleinductor}(t) > 3A \\ &S_5: I_{s5t}(t) > 1.5A \end{aligned} \tag{27}$$

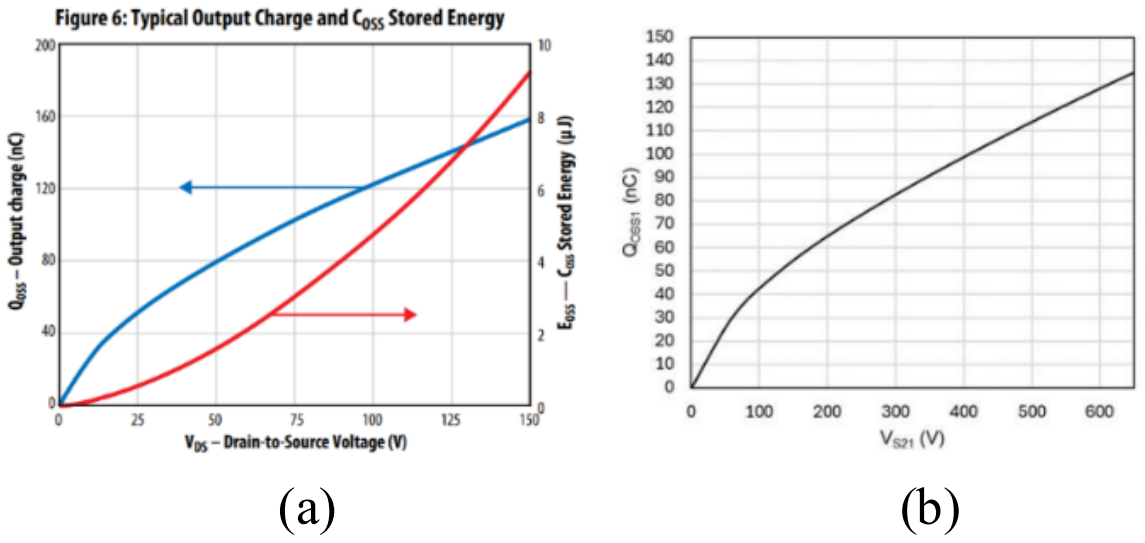

Fig. 14 (a) $Q_{oss}$ and $E_{oss}$ of EPC2305 (b) $Q_{oss}$ of NV6428.

Accounting for these distinct components, the total turn-on currents across a grid cycle for $S_1$, $S_2$ and $S_5$ are illustrated in Fig. 15.

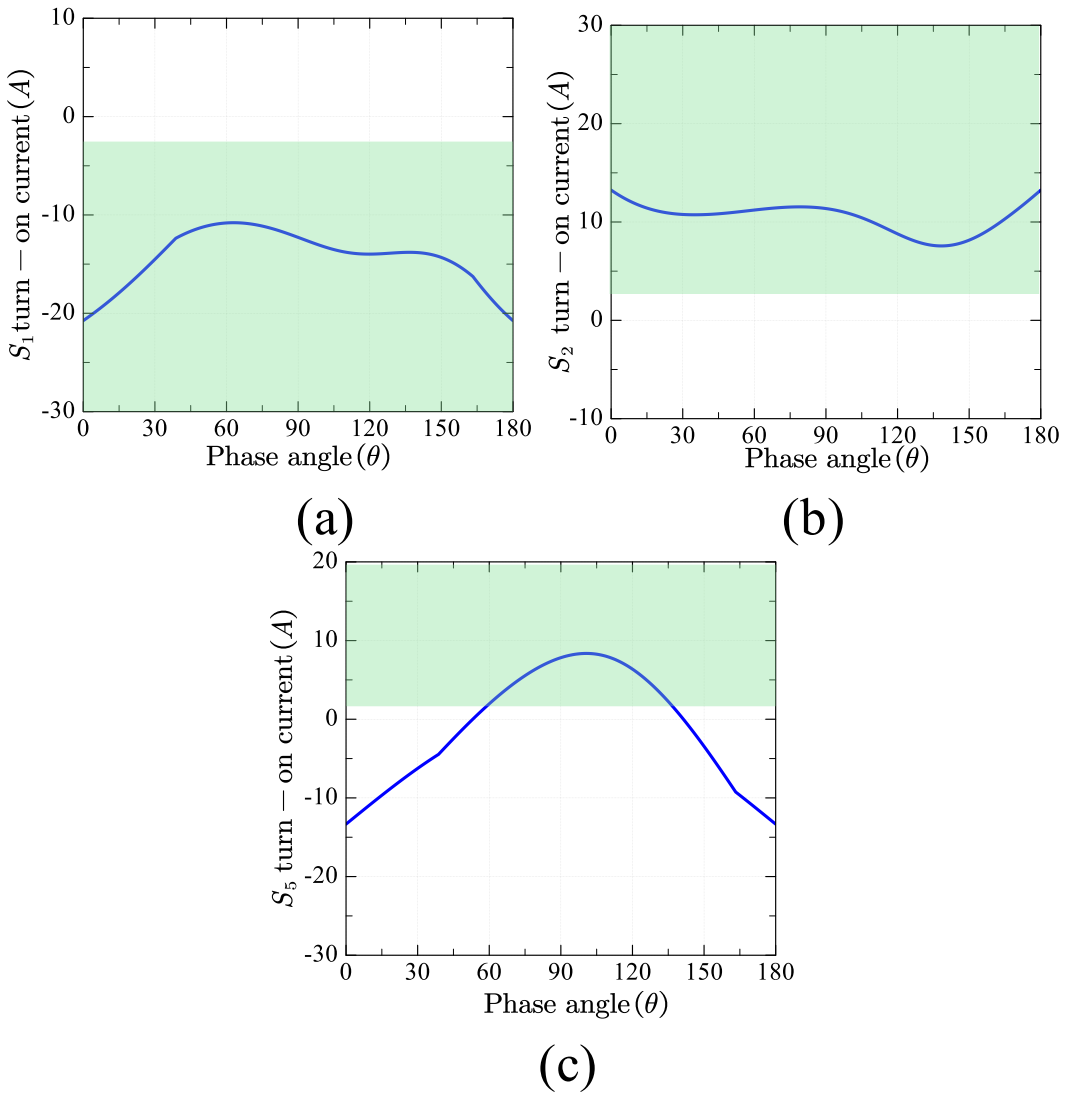

Fig. 15 Turn-on current for phase angles for (a) $S_1$ (b) $S_2$ (c) $S_5$.

Notably, $S_1$ and $S_2$ maintain ZVS across the entire grid cycle. This soft-switching performance is primarily attributed to the auxiliary current provided by the coupled inductor, which ensures sufficient commutation current even at low power levels. On the other hand, $S_5$ is susceptible to losing ZVS near the zero crossings of the output voltage, where the transformer current alone is insufficient to fully discharge the switch output capacitance. Therefore, $S_5$ ZVS range is included as an optimization indicator. To determine optimal $C_p$ value, $S_5$ ZVS percentage is swept versus feasible $C_p$ and illustrated in Fig. 16.

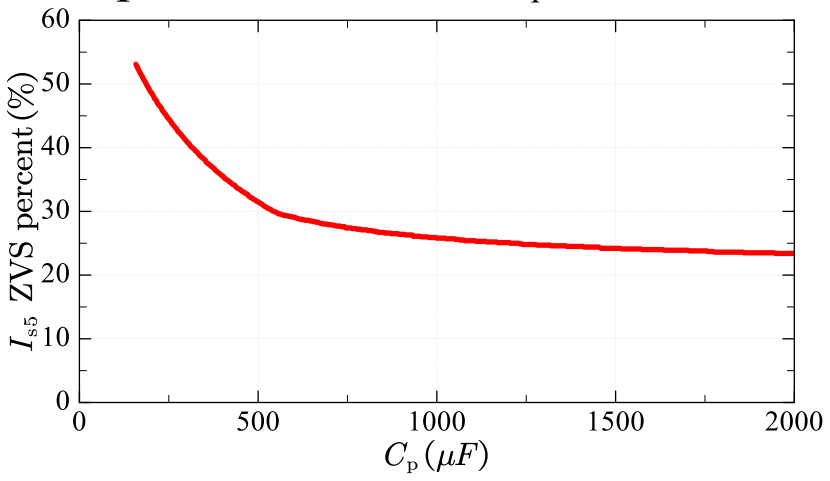

Fig. 16 $I_{s5}$ ZVS percent sweeping under different $C_p$.

### *3) N and $L_k$ Optimization*

Using the optimal $C_p$ for each $N$ and $L_k$ combination, the minimum RMS current under $N$ and $L_k$ combination can be obtained and plotted in Fig. 17. The optimal $N$ and $L_k$ are highlighted with a red star.

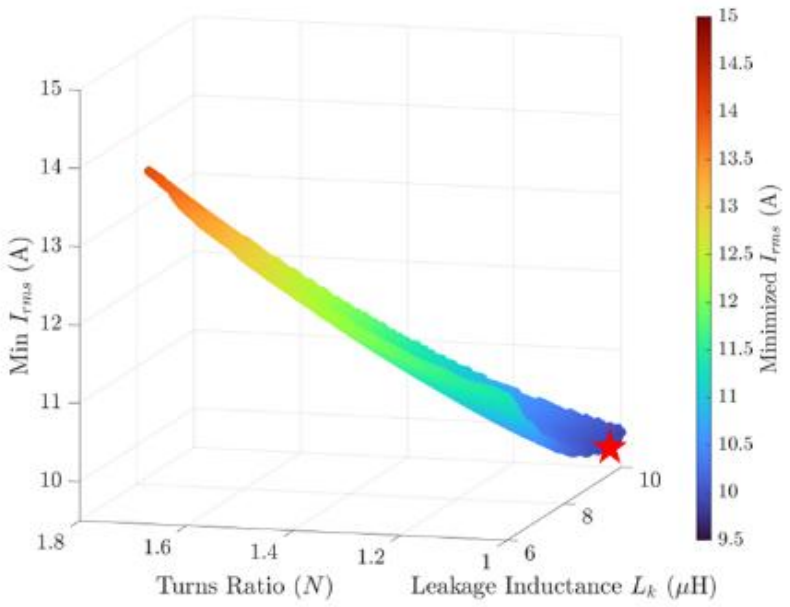

Fig. 17 Minimum transformer RMS current versus $N$ and $L_k$ values.

Similarly, the average turn-off current and $I_{s5}$-based ZVS percentage can be obtained based on Fig. 13 and Fig. 16, respectively.

Following a procedure similar to the derivation of Fig. 13, the optimal average device turn-off current under all $N$ and $L_k$ values can be derived and plotted in Fig. 18. The optimal operating point is highlighted with a red star.

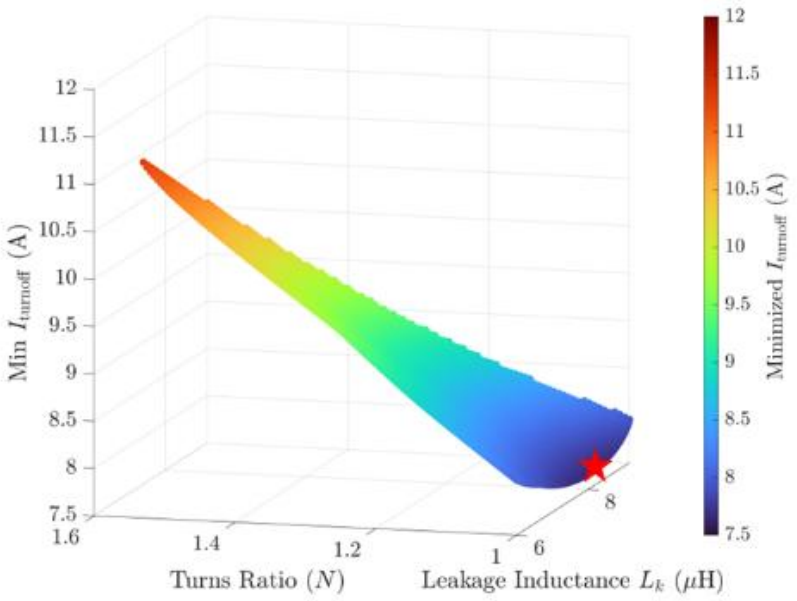

Fig. 18 Minimum average device turn-off current versus $N$ and $L_k$ values.

Likewise, based on Fig. 16, the optimal $I_{s5}$-based ZVS percentage under all $N$ and $L_k$ values is extracted and mapped in Fig. 19, with the optimal combination again indicated by a red star.

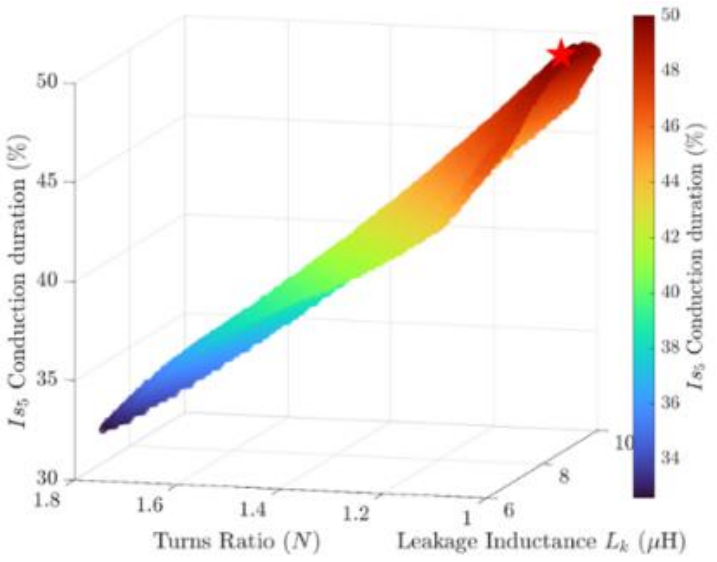

Fig. 19 $S_5$ ZVS percent versus $N$ and $L_k$ values.

### *4) Loss-based $U_{cpmax}$ Optimization*

$U_{cpmax}$ is swept from 80 V to 380 V, and the corresponding optimization results are shown in Fig. 20. The blue curve is the optimal $C_p$ at each $U_{cpmax}$, while the red curve represents the optimal parameter at that same operating point.

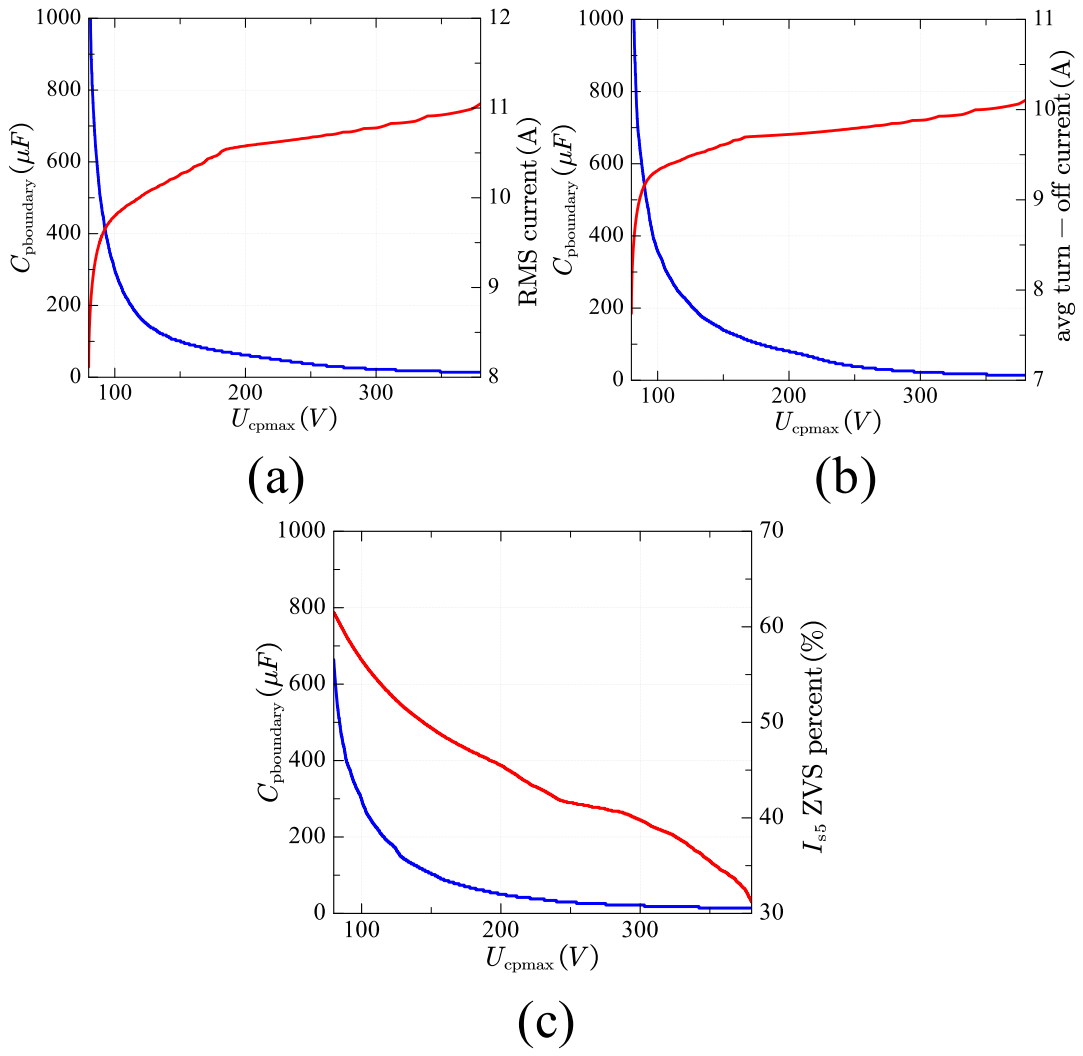

Fig. 20 Optimal parameters versus $U_{cpmax}$ (a) transformer RMS current (b) average turn-off current (c) $S_5$ ZVS percent.

Based on Fig. 20, the device loss can be derived. The device conduction loss is calculated as:

$$P_{\text{cond_device}} = I_{\text{RMS}}^2 \cdot R_{\text{ds,on}} \tag{28}$$

where $I_{rms}$ is the RMS current flowing through the device and $R_{ds,on}$ is the device on-state resistance.

While the DC-side switches maintain ZVS across the entire operating range, the AC-side switches may experience hard-switching under certain conditions. Consequently, the total switching loss accounts for both turn-on and turn-off loss.

The turn-on loss applies only to $S_5$ and $S_6$ and can be calculated according to Fig. 20(c) whereas the turn-off loss of $S_1$ to $S_6$ can be calculated according to Fig. 20(b).

Regarding the transformer loss, both the conduction loss and core loss should be evaluated.

The winding loss is calculated from the DC winding resistance scaled by the AC resistance factor of Dowell's model [23], which increases with the switching frequency because of the skin and proximity effects. The winding loss is expressed as:

$$P_{\text{cond}} = F_{\text{R_pri}}(f_{\text{s}}) I_{\text{pri}}^2 R_{\text{DC_pri}} + F_{\text{R_sec}}(f_{\text{s}}) I_{\text{sec}}^2 R_{\text{DC_sec}} \tag{29}$$

where $F_{\text{R_pri}}$ and $F_{\text{R_sec}}$ are the AC resistance factors at the switching frequency obtained from Dowell's model. $I_{pri}$ is the transformer primary RMS current and $I_{sec}$ is the transformer secondary RMS current. $R_{\text{DC_pri}}$ and $R_{\text{DC_sec}}$ represent the DC resistance of the primary and secondary windings of the transformer, respectively.

The core loss is commonly estimated using the Steinmetz equation, which is valid only for a sinusoidal flux density:

$$P_{\text{v}} = k \cdot f^{\alpha} \cdot B^{\beta} \tag{30}$$

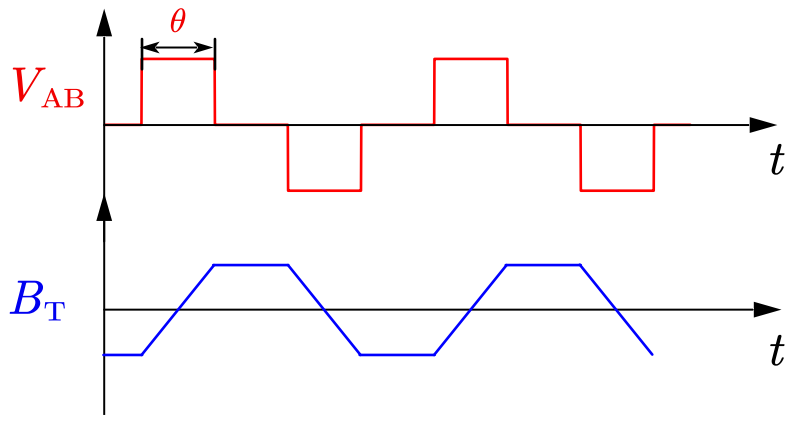

Fig. 21 Trapezoidal waveform of B field in the transformer.

A core loss model for rectangular voltage excitation was proposed in [24]. Under rectangular voltage waveform with 50% duty cycle, the core loss can be expressed as:

$$P_{\mathrm{v_rec}} = \frac{8}{\pi^2} P_{\mathrm{v_sin}} \tag{31}$$

However, due to the trapezoidal magnetic flux waveform caused by internal phase shift shown in Fig. 21, this model cannot be applied directly. Using the improved generalized Steinmetz equation[25], core loss density can be calculated as:

$$P_{\mathrm{v}} = \sum_{i} \frac{1}{T} \int_{T} k_{\mathrm{i}} \left| \frac{dB}{dt} \right|^{\alpha} |B_{\mathrm{m}}|^{\beta} dt = 4^{\alpha} k_1 |B_{\mathrm{m}}|^{\beta} \left( \frac{\theta}{\pi} \right)^{1-\alpha} f_{\mathrm{s}}^{\alpha} \tag{32}$$

where $k_1$ is a constant in iGSE. Since the amplitude of transformer excitation voltage is $V_{\mathrm{in}}/d_{\mathrm{p}}$, the peak magnetic flux $B_{\mathrm{m}}$ can be calculated as:

$$B_{\mathrm{m}} = \frac{V_{\mathrm{in}}}{4 A_{\mathrm{e}} f_{\mathrm{s}} N_{\mathrm{pri}}} \tag{33}$$

According to (30)-(33), $P_{\mathrm{v}}$ can be calculated:

$$P_{\mathrm{v}}(V_{\mathrm{in}}, \theta, f_{\mathrm{s}}) = P_{\mathrm{v_rec}} \cdot \left( \frac{V_{\mathrm{in}}}{V_{\mathrm{in_rec}}} \right)^{\beta} \left( \frac{\theta}{\pi} \right)^{1-\alpha} \left( \frac{f_{\mathrm{s}}}{f_{\mathrm{s_rec}}} \right)^{\alpha-\beta} \tag{34}$$

Combining Fig. 20 and (28)-(34), the total loss can be derived and shown as the pink curve in Fig. 22(a). Similarly, utilizing the data from the red curve in Fig. 20, the decoupling capacitor volume can be determined and plotted as blue curve in Fig. 22(a). Based on Fig. 22(a), capacitor volume versus total loss is mapped in Fig. 22(b). The optimal point corresponds to the red star with a total loss of 8.8W. In this case, $U_{\mathrm{cpmax}}$=115V is identified as the optimal operating voltage.

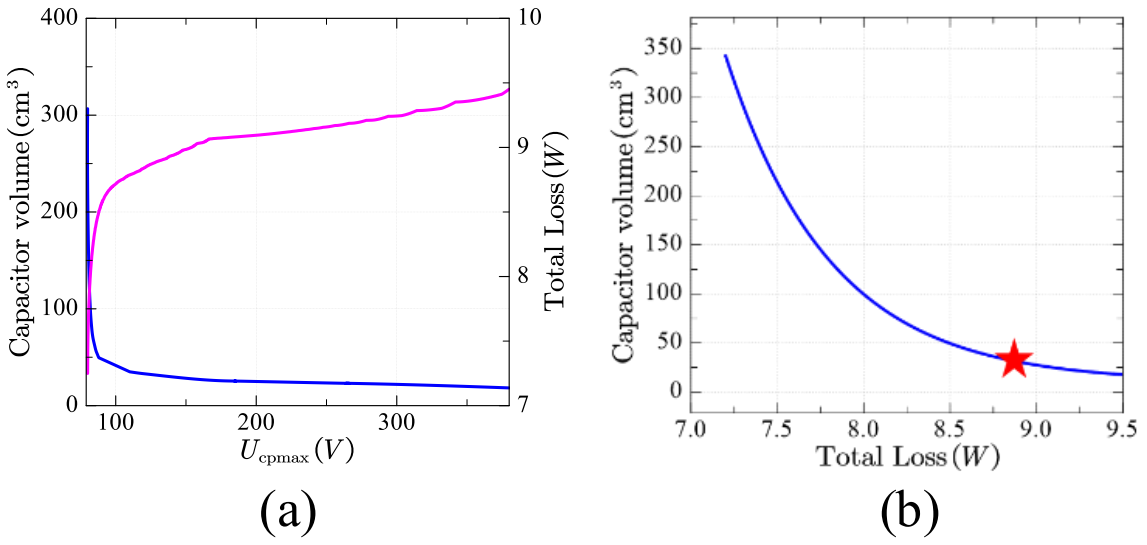

Fig. 22 (a) capacitor volume and total loss versus $U_{\mathrm{cpmax}}$ (b) capacitor volume versus total loss.

Based on the trade-off between capacitor volume and total loss shown in Fig. 22, the final design point ($N$=1, $L_{\mathrm{k}}$=7.3$\mu$H, $U_{\mathrm{cpmax}}$=115V, $C_{\mathrm{p}}$=250$\mu$F) is located at the knee of the trade-off curve.

### *E. Control Block Diagram*

Fig. 23 illustrates the control block diagram of the single stage microinverter.

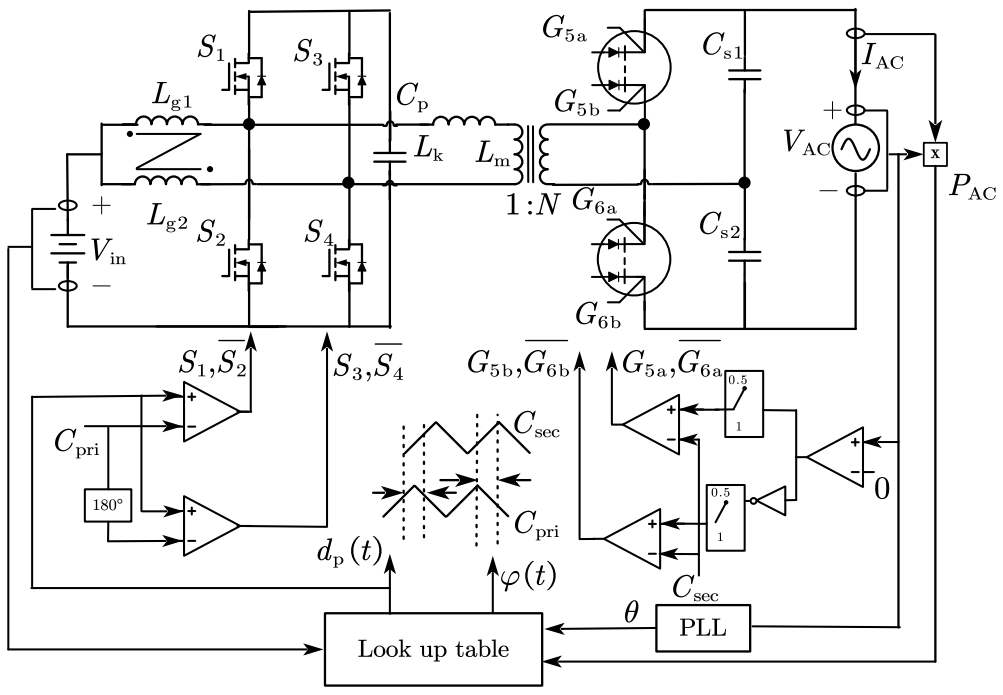

Fig. 23 Control block diagram.

$V_{\mathrm{in}}$ and $P_{\mathrm{AC}}$ select the look-up table that stores the optimized modulation trajectories. The sampled $I_{\mathrm{AC}}$ and $V_{\mathrm{AC}}$ are used to reconstruct $P_{\mathrm{AC}}$. The instantaneous AC output voltage then determines the phase angle, which yields the instantaneous $d_{\mathrm{p}}$ and $\varphi$ values. Once instantaneous $d_{\mathrm{p}}$ and $\varphi$ are known, the gate signals for all switches can be generated based on the carrier waveform.

$d_{\mathrm{p}}$ represents the duty cycle for $S_1$ with $S_2$ complementary to $S_1$. $S_3$ carries a 180 degree phase shift relative to $S_1$, and $S_4$ is complementary to $S_3$. On the secondary side, the carrier waveform is phase-shifted by $\varphi$ relative to the primary-side carrier. For $S_5$, when $V_{\mathrm{ac}}$ is larger than 0, $S_{\mathrm{5b}}$ and $S_{\mathrm{6b}}$ remain on continuously while $S_{\mathrm{5a}}$ and $S_{\mathrm{6a}}$ switch at 50% duty cycle. When $V_{\mathrm{ac}}$ is smaller than 0, $S_{\mathrm{5a}}$ and $S_{\mathrm{6a}}$ remain on continuously while $S_{\mathrm{5b}}$ and $S_{\mathrm{6b}}$ switch at 50%.

## V. EXPERIMENTAL VERIFICATION

To validate the effectiveness of the proposed control strategy and optimization framework, a 300 W experimental prototype was developed, as shown in Fig. 24. The comprehensive hardware specifications and experimental parameters used for testing are summarized in TABLE V.

On the primary side, EPC2305 GaN FETs with a 150 V rating are utilized for their low on-resistance and superior switching characteristics. The secondary side employs a four-quadrant bidirectional switch architecture, utilizing the Navitas NV6428 bidirectional GaN devices. To minimize magnetic losses, the high-frequency transformer is constructed using 3C95 ferrite material with ELP 43/28/10 core geometry. The control algorithms, including the optimized $d_{\mathrm{p}}$ and $\varphi$ trajectories, are implemented on TI F28379D LaunchPad™ development kit.

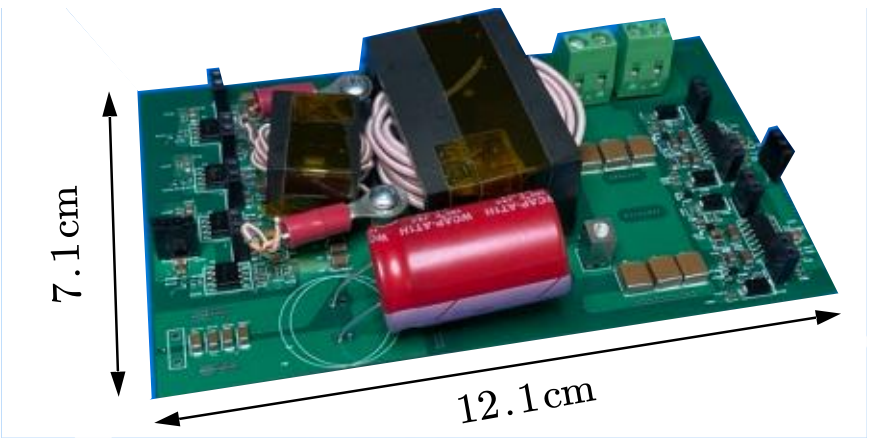

Fig. 24 Experimental prototype.

TABLE V
EXPERIMENTAL CIRCUIT PARAMETERS

| Parameter | Symbol | Value |
| --- | --- | --- |
| Input voltage | $V_{\mathrm{in}}$ | 40-60 V |
| AC output voltage | $V_{\mathrm{out}}$ | 120 Vrms |
| Turns number (DC:AC) | $N_{\mathrm{p}}$:$N_{\mathrm{s}}$ | 5:5 |
| Leakage inductance | $L_{\mathrm{k}}$ | 7.3$\mu$H |
| Switching frequency | $f_{\mathrm{s}}$ | 200 kHz |
| Grid frequency | $f_{\mathrm{g}}$ | 60 Hz |
| Clamping capacitor | $C_{\mathrm{p}}$ | 250$\mu$F |
| DC side switches | $S_1$-$S_4$ | EPC2305 |
| AC side bidirectional switches | $S_5$-$S_6$ | NV6428 |
| AC side capacitor | $C_{\mathrm{s1}}$, $C_{\mathrm{s2}}$ | 6.6$\mu$F |

Leveraging a top-side cooling design, components are strategically mounted on both sides of the PCB to maximize space utilization. Furthermore, the high switching frequency of 200 kHz allows for a substantial reduction in the transformer's physical footprint. Consequently, the prototype achieves a compact size of only 12.1 cm in length and 7.1 cm in width.

The DC input is provided by a TDK-Lambda GEN60-25 Programmable DC Power Supply. High-fidelity signal acquisition is ensured using Tektronix TCP0030A current probes and THDP0200 differential voltage probes. All experimental waveforms are captured via a Tektronix MSO54B oscilloscope with a 1 GHz bandwidth, ensuring accurate characterization of high-frequency switching transitions.

## *A. Steady-State Waveform*

Utilizing the experimental prototype shown in Fig. 24, the steady-state performance was evaluated at an input voltage of $V_{in}$=40V. For this test case, the load resistance is set as 48Ω, resulting in a rated output power of 300W.

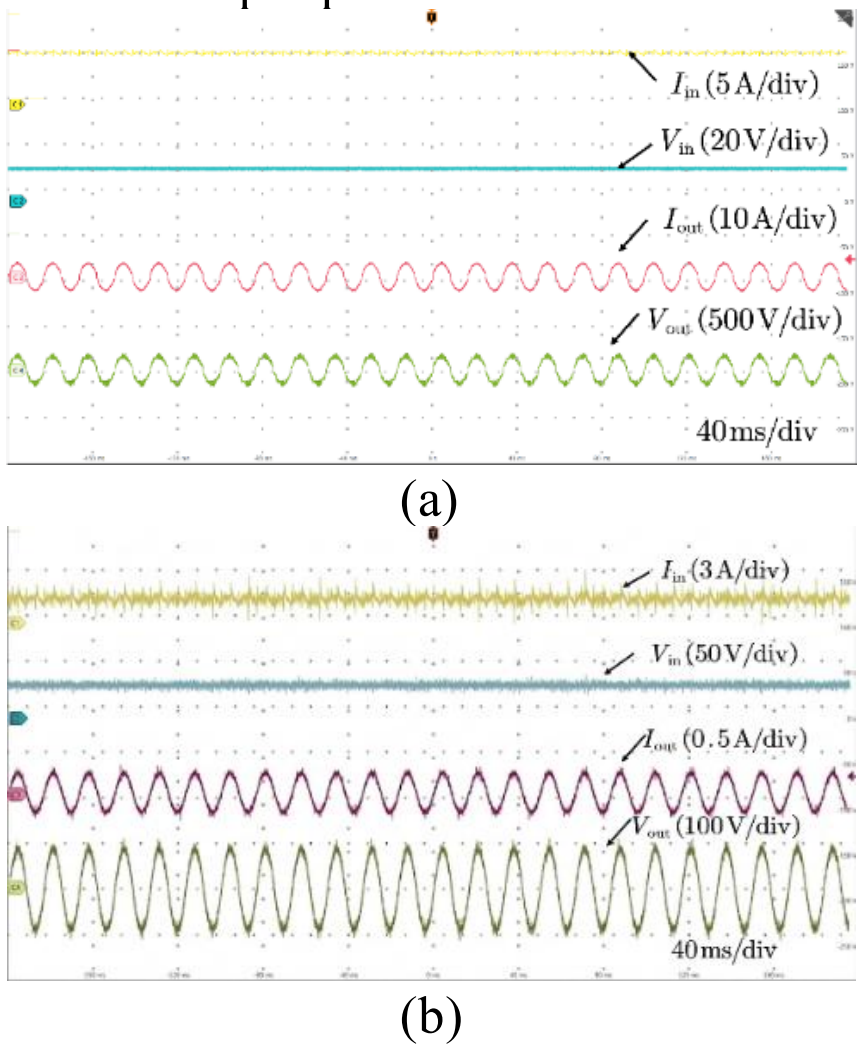

Fig. 25 Steady-state waveform. (a) $V_{in}$=40V at full load (b) $V_{in}$=40V at 25% load.

As illustrated in Fig. 25, the input current $I_{in}$ indicated in yellow curve remains nearly constant throughout the grid cycle for both full load and light load condition. In contrast, without power decoupling, the input current typically exhibits large double-line frequency oscillations. This result validates the effectiveness of the proposed modulation strategy.

Furthermore, the decoupling capacitor voltage $U_{cp}$ is presented in Fig. 26. The waveform demonstrates that the double line frequency power ripple is successfully absorbed by the capacitor. Consequently, a stable DC input is maintained while the capacitor voltage fluctuates to buffer the energy. These measurements collectively verify the system's ability to decouple the pulsating AC load from the DC source.

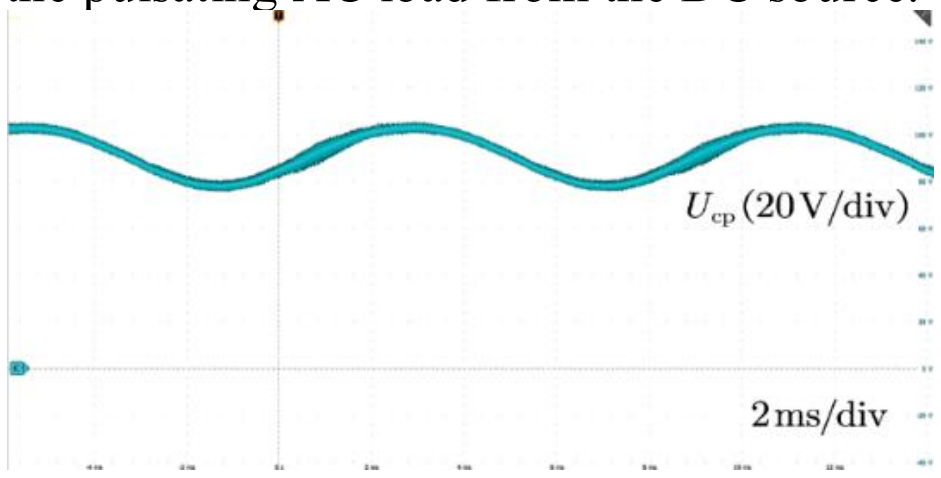

Fig. 26 Capacitor voltage.

Beyond the system-level performance, the transformer switching waveforms are captured in Fig. 27, including the full load condition in Fig. 27(a) and light load condition in Fig. 27(b). The blue and red traces represent the primary voltage $V_{AB}$ and secondary side voltage $V_{CD}$, respectively, while the yellow trace depicts the transformer current.

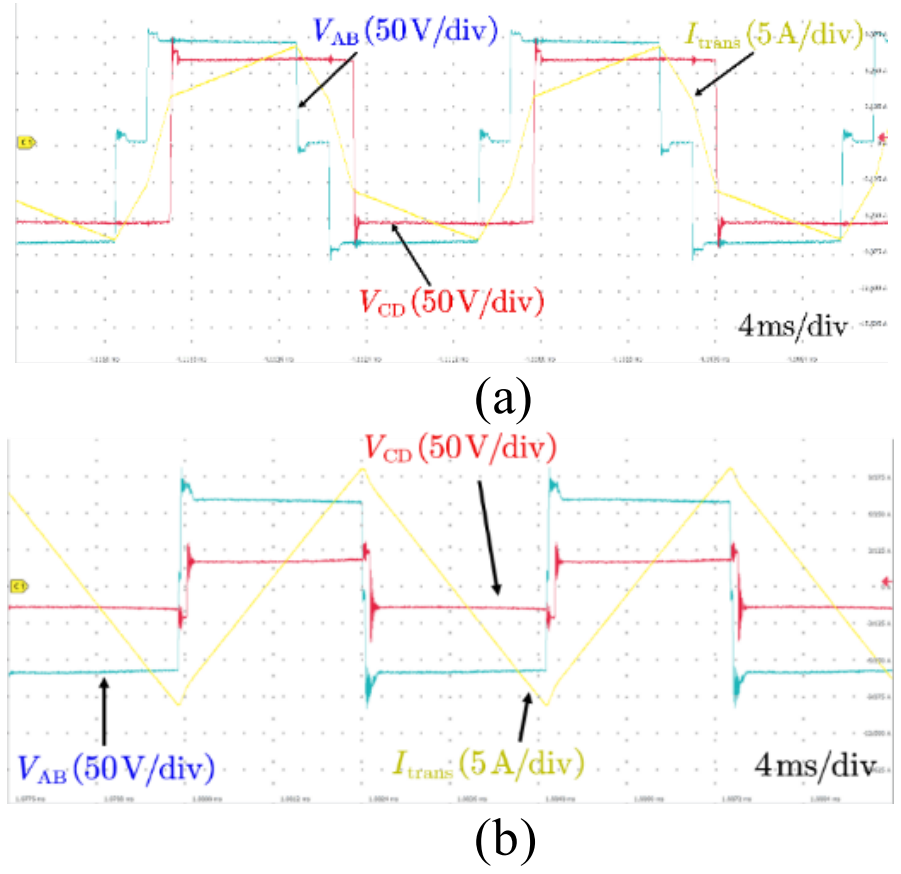

Fig. 27 Transformer steady-state waveform (a) at full load (b) at light load.

## *B. ZVS Verification*

In addition to the steady-state performance, the ZVS condition must be verified.

As predicted by the analysis in Fig. 15, $S_1$ and $S_2$ are expected to maintain ZVS across the entire operating range. To confirm this capability, the drain-source voltage $V_{ds}$ and gate-source voltage $V_{gs}$ are measured.

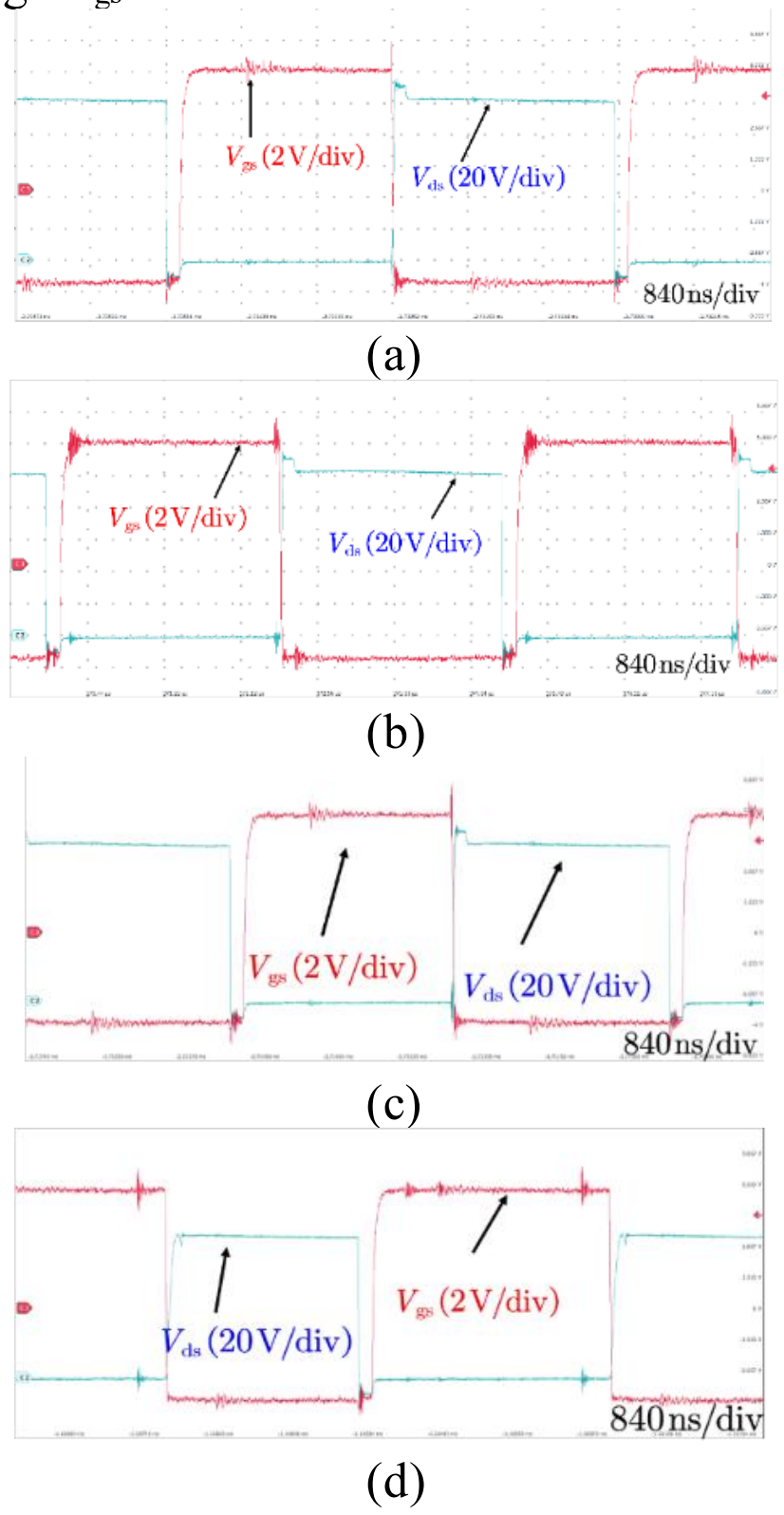

Fig. 28 $V_{ds}$ and $V_{gs}$ waveforms of $S_1$ (a) $V_{out}$=170V at full load (b) $V_{out}$=50V at full load (c) $V_{out}$=170V at 25% load (d) $V_{out}$=50V at 25% load.

Fig. 28 illustrates the turn-on transition for $S_1$ for full load and 25% load case, where the blue trace represents $V_{ds}$ and the red trace represents $V_{gs}$ curve. As shown, $V_{ds}$ falls completely to zero before $V_{gs}$ begins to rise. This sequence confirms that the parasitic output capacitance has been fully discharged by the inductive current, thereby achieving ZVS of $S_1$ at all tested operating points.

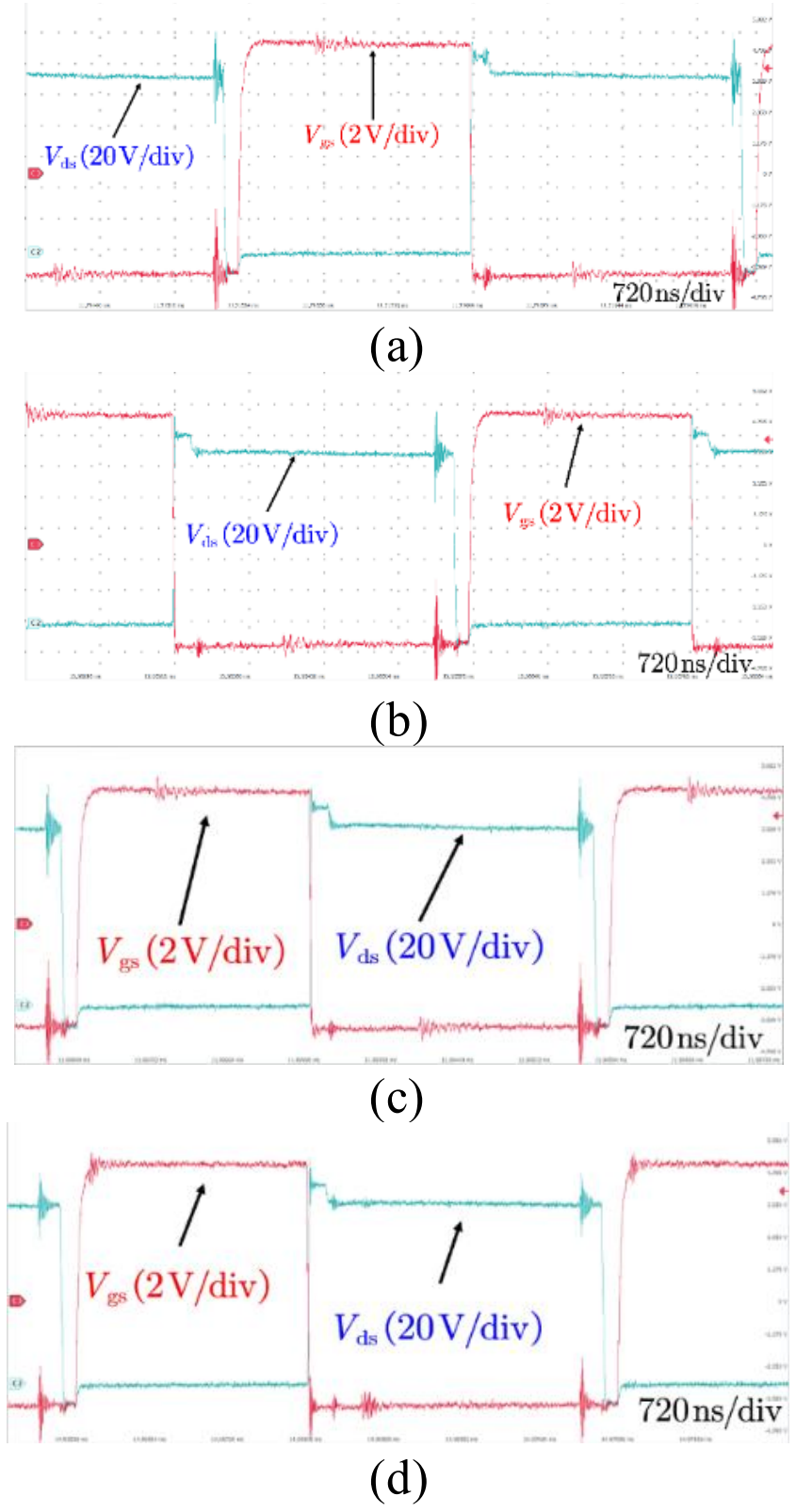

Fig. 29 $V_{ds}$ and $V_{gs}$ waveforms of $S_2$ (a) $V_{out}$=170V at full load (b) $V_{out}$=50V at full load (c) $V_{out}$=170V at 25% load (d) $V_{out}$=50V at 25% load.

Similarly, the switching transition for $S_2$ is captured and presented in Fig. 29 for full load and 25% load case, where the blue trace represents $V_{ds}$ and the red trace represents $V_{gs}$ curve. The waveforms show that $V_{ds}$ is fully discharged to zero by the commutation current prior to the rising edge of the gate signal $V_{gs}$. This sequence confirms that the parasitic output capacitance has been fully discharged by the inductive current, thereby achieving ZVS of $S_2$ at all tested operating points.

Similarly, $V_{ds}$ and $V_{gs}$ waveforms for $S_5$ are captured in Fig. 30. At full load case in Fig. 30(a) and 25% load case in Fig. 30(c), $V_{ds}$ is fully discharged before $V_{gs}$ increases, verifying ZVS performance. However, at low instantaneous output voltage (Vout = 50 V) in Fig. 30(b) and Fig. 30(d), $V_{gs}$ rises while $V_{ds}$ is still at a positive value, indicating that $S_5$ loses ZVS. This observation confirms that $S_5$ achieves ZVS only between approximately 40° and 140° of the line cycle, consistent with the analysis in Fig. 15.

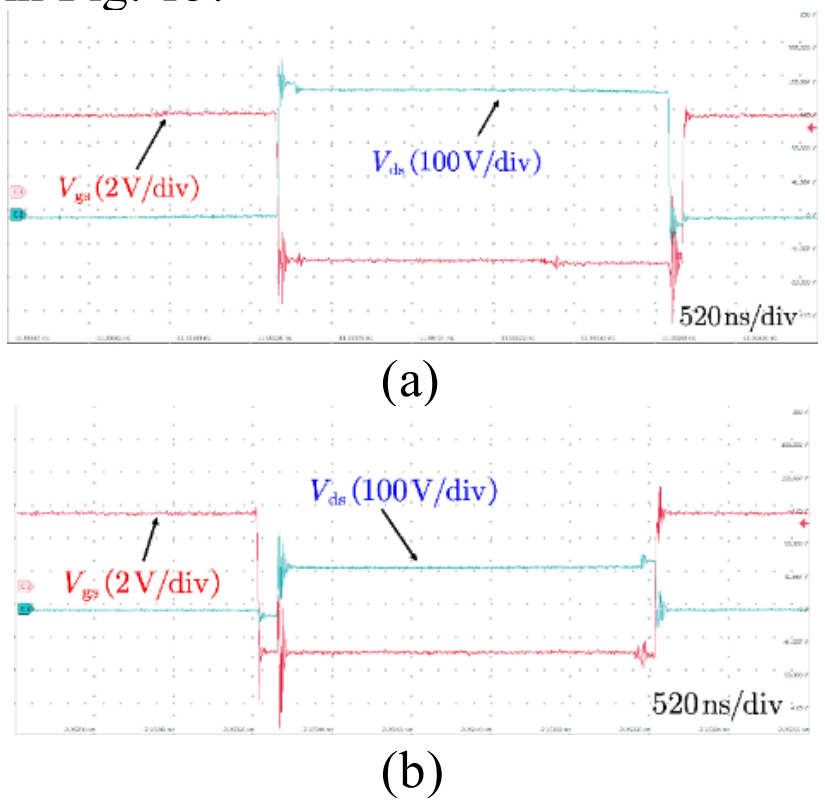

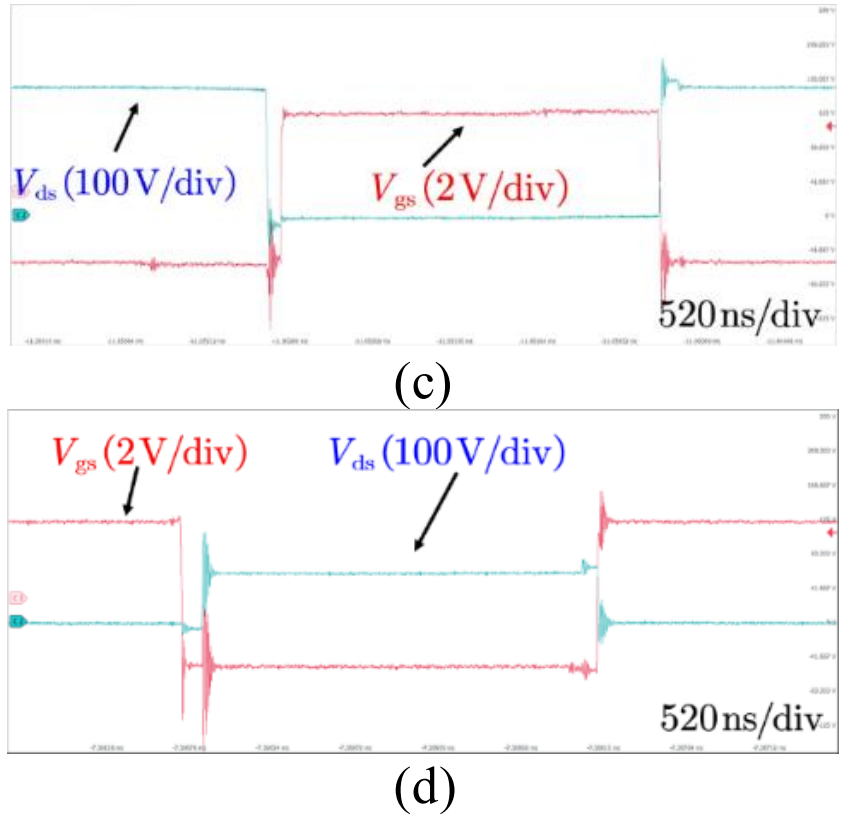

Fig. 30 $V_{ds}$ and $V_{gs}$ waveforms of $S_5$ (a) $V_{out}$=170V at full load (b) $V_{out}$=50V at full load (c) $V_{out}$=170V at 25% load (d) $V_{out}$=50V at 25% load.

### *C. Efficiency and Loss Breakdown*

The system efficiency was characterized under various $V_{in}$ and load conditions using a Keysight PA2203A IntegraVision Power Analyzer. The results are illustrated in Fig. 31.

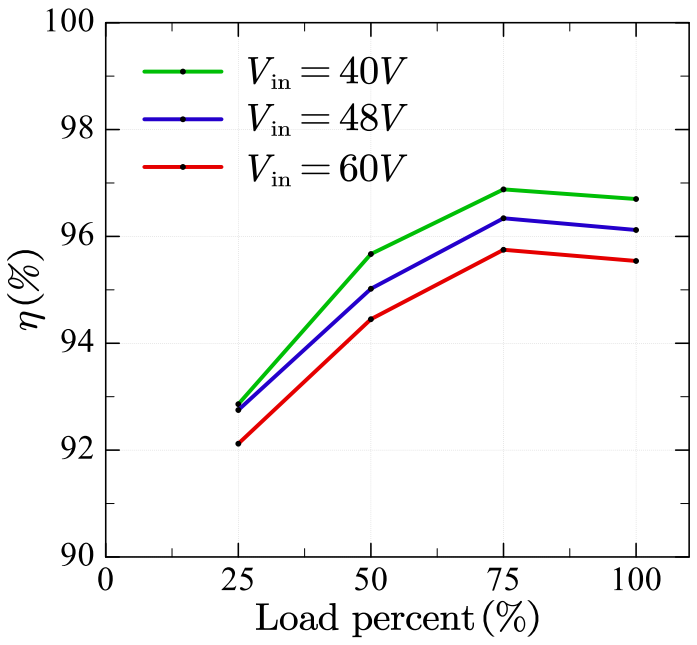

Fig. 31 Efficiency measurement results.

The prototype achieves a peak efficiency of 96.9%, demonstrating the effectiveness of the optimized $N$, $L_k$, $C_p$ and $U_{cpmax}$ selection, combined with the implementation of the optimized modulation strategy.

Following the efficiency measurement, a detailed loss breakdown was performed for $V_{in}$=40V at full load condition. Based on the loss models in Section IV-D, the calculated loss breakdown is presented in Fig. 32.

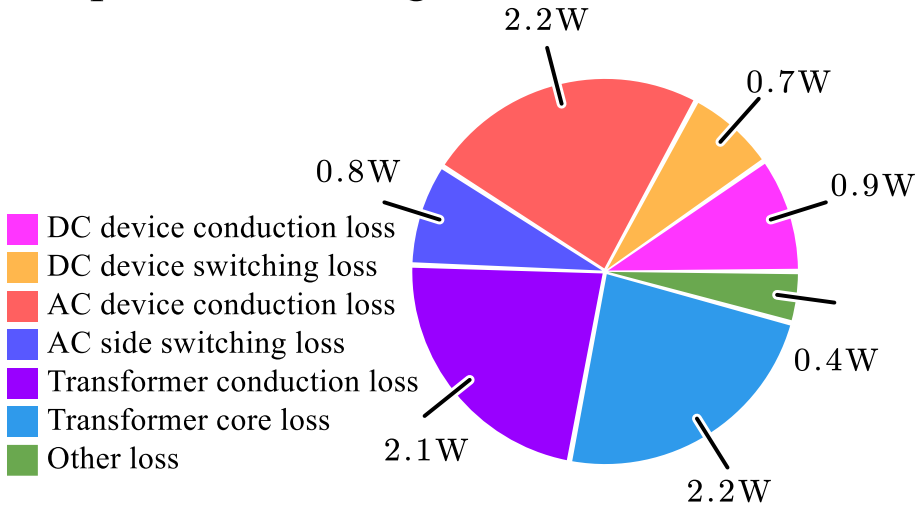

Fig. 32 Loss breakdown when $V_{in}$=40V at full load condition.

The results indicate that device losses and transformer losses constitute the dominant portions of the total loss. Beyond these dominant contributors, the remaining losses are attributed to secondary parasitics, including via resistances, Equivalent Series Resistance (ESR) losses within the power and decoupling capacitors, and conduction losses in the high-current PCB traces.

## *D. Comparison with other Papers*

TABLE VI provides a comparative summary of the proposed microinverter against existing literature. The topologies presented in [8], [19], [26], [27], [28] lack integrated APD, necessitating large, bulky electrolytic capacitors in parallel with the DC source to mitigate double-line frequency ripples. This conventional approach inherently compromises system reliability and increases the physical volume.

While [29], [30], [31], [32], [33], [34] incorporate APD function to reduce capacitance requirements, they rely on complex auxiliary circuits, which add components, cost, and control complexity. Similarly, the methods in [35], [36] achieve APD using a single capacitor but still require high-capacitance electrolytic capacitors and lack a comprehensive efficiency optimization framework.

In contrast, the proposed system achieves APD without additional power stage components. By leveraging the existing topology combined with an optimized control trajectory, the required capacitance is reduced by 95% compared to [35], [36].

Voltage rating and capacitance alone do not indicate how large the capacitor is relative to the system, or how effectively it is being used. To enable a fair, size-independent comparison with prior APD based DAB microinverters, we introduce three normalized metrics: normalized voltage swing, normalized capacitor energy, and energy utilization rate. Each is defined as below.

1. Normalized voltage swing captures the actual voltage swing over the selected peak operational voltage of capacitor:

$$\text{Normalized voltage swing} = \frac{U_{\text{cpmax}} - U_{\text{cpmin}}}{U_{\text{cpmax}}} \tag{35}$$

where $U_{\text{cpmax}}$ and $U_{\text{cpmin}}$ are the maximum and minimum voltage on the capacitor.

2. Normalized capacitor energy removes the influence of output power on raw stored energy, so designs at different power levels can be compared on equal output power. Since stored energy scales linearly with output power, we normalize to a common reference power $P_{\text{norm}}$ (300 W, this paper's nominal output):

$$E_{\text{cap_norm}} = \frac{1}{2} C U_{\text{cpmax}}^2 \cdot \frac{P_{\text{norm}}}{P} \tag{36}$$

3. Energy utilization rate then combines 1 and 2 to show what fraction of the capacitor's maximum stored energy is actually utilized during the voltage swing:

$$\text{Energy utilization rate} = \frac{\frac{1}{2} C (U_{\text{cpmax}}^2 - U_{\text{cpmin}}^2)}{\frac{1}{2} C (U_{\text{cpmax}}^2 - 0^2)} \tag{37}$$

Applying (35)–(37) to this work and to the referenced designs gives the results in TABLE VI and Fig. 33. As the figure shows, this paper achieves the lowest normalized capacitor energy and, correspondingly, the highest energy utilization rate, together with the highest normalized voltage swing. This point sits furthest along the better direction in Fig. 33, indicating the capacitor is both smaller relative to power level and more fully exploited than in the compared works, which implies a smaller and lower-cost decoupling capacitor.

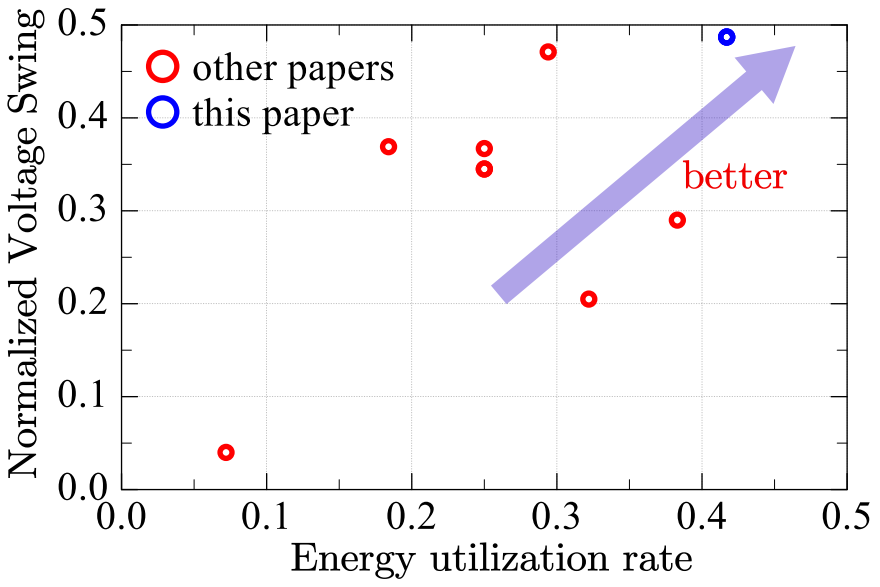

Fig. 33 Normalized voltage swing versus energy utilization rate.

# VI. CONCLUSION

This paper presents a modulation strategy for a single stage microinverter to eliminate the double line frequency input current ripple. By strategically utilizing the existing clamping capacitor of the current-fed DAB as an energy buffer, the proposed system achieves APD without additional hardware components. Furthermore, a comprehensive multi-objective optimization framework was implemented to refine the hardware parameters and switching trajectories, achieving low loss and primary-side ZVS over the entire line cycle. The effectiveness of this approach was validated through a 300 W experimental prototype, which demonstrated at least 95% reduction in required decoupling capacitance and achieved a peak efficiency of 96.9%. These results indicate that the proposed method improves the power density of single stage microinverters and, by enabling film or ceramic decoupling capacitors, removes a major lifetime-limiting component. Closed-loop control and grid-connected operation will be addressed in future work.

TABLE VI
COMPARISON WITH OTHER PAPERS

| Paper | Topology (DC+AC) | Extra Component for APD | Normalized voltage swing | Normalized capacitor energy(J) | Utilization rate | Efficiency | Year |
| --- | --- | --- | --- | --- | --- | --- | --- |
| [8] | FB+HB | No APD function | N/A | N/A | N/A | 97.9%(200W) | 2025 |
| [19] | FB+FB | No APD function | N/A | N/A | N/A | 95%(500W) | 2023 |
| [26] | FB+FB chopper | No APD function | N/A | N/A | N/A | 94%(600W) | 2025 |
| [27] | FB+FB chopper | No APD function | N/A | N/A | N/A | 93%(600W) | 2024 |
| [28] | FB+FB | No APD function | N/A | N/A | N/A | 96%(500W) | 2024 |
| [30] | Flyback-based | Four diodes, two switches, one capacitor | 0.072 | 19.86 | 0.04 | 93%(100W) | 2024 |
| [31] | FB+FB | Two switches, one capacitor, one inductor | 0.383 | 2.741 | 0.29 | 95.3%(400W) | 2024 |
| [32] | Buck-based | Two switches, one capacitor, one inductor | 0.294 | 1.965 | 0.418 | 93%(300W) | 2022 |
| [33] | FB+FB | Two switches, two capacitors, two inductors | 0.250 | 2.177 | 0.366 | N/A | 2023 |
| [34] | FB+cyclo | Four switches, two capacitors | 0.322 | 3.869 | 0.205 | 91.3%(300W) | 2026 |
| [35] | FB+HB | One capacitor | 0.250 | 3.318 | 0.24 | 89.3%(500W) | 2025 |
| [36] | FB+HB | One capacitor | 0.250 | 3.318 | 0.24 | 89.2%(500W) | 2026 |
| This paper | CFFB+HB | No extra component | 0.417 | 1.8 | 0.44 | 96.9%(300W) | |

## APPENDIX

The primary side coupled inductor is illustrated in Fig. 34. Here, $L_{g1}$ and $L_{g2}$ denote the coupled inductors, which handle the total input current $I_{in}$. The branch currents flowing through $L_{g1}$ and $L_{g2}$ are represented by $I_1$ and $I_2$, respectively. $V_1$ and $V_2$ denote the voltages across each respective inductor.

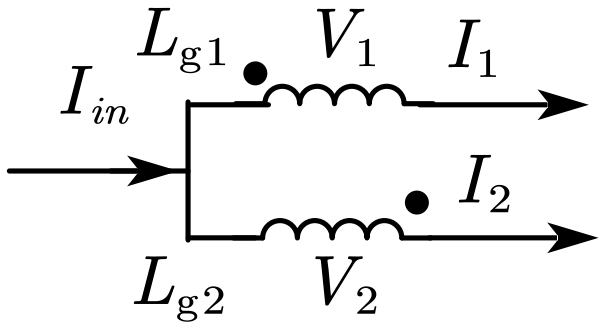

Fig. 34 Circuit of inversely coupled inductor.

Based on the configuration in Fig. 34, inductor voltage $V_1$ and $V_2$ can be expressed as:

$$V_1 = L_1 \frac{di_1}{dt} - M \frac{di_2}{dt}, V_2 = -M \frac{di_1}{dt} + L_2 \frac{di_2}{dt} \tag{A.1}$$

According to (A.1), it can be combined and modified to:

$$LV_1 + MV_2 = (L^2 - M^2) \frac{di_1}{dt} \tag{A.2}$$

Therefore, to derive the equivalent inductance, $V_1$ and $V_2$ must be determined for each switching interval.

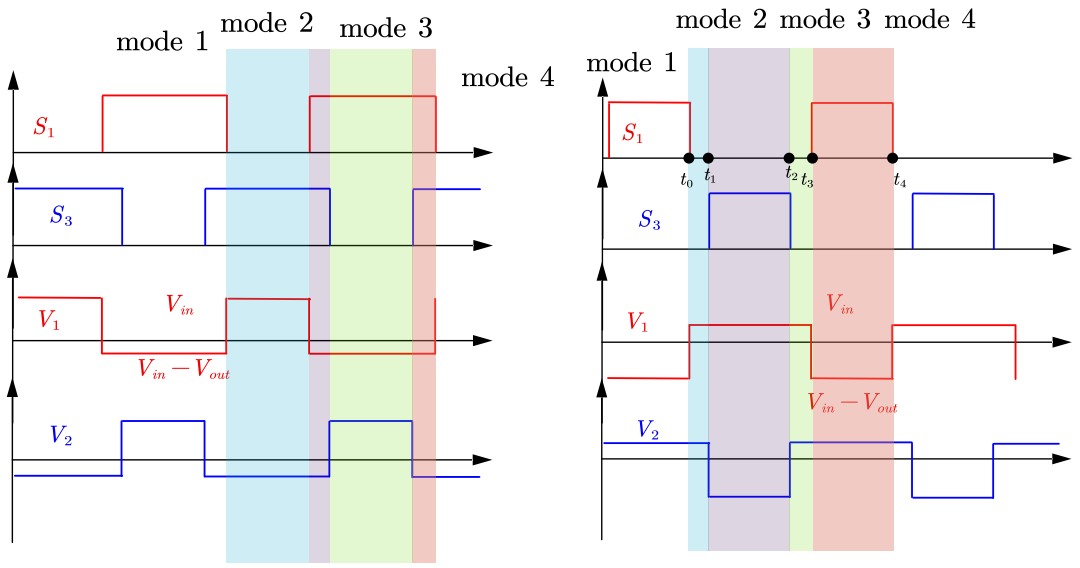

(a) (b)

Fig. 35 Coupled inductor operating waveform when (a) $d_p > 0.5$ (b) $d_p < 0.5$.

The operation of the coupled inductors varies significantly depending on the duty cycle; therefore, the cases for $d_p < 0.5$ and $d_p > 0.5$ are analyzed separately. The theoretical operating waveforms for these conditions are illustrated in Fig. 35. For the case where $d_p > 0.5$, the switching period is divided into four distinct operating modes, as shown in Fig. 35(a).

For instance, during mode 1 labelled blue in Fig. 35(a), $V_1$ and $V_2$ can be derived according to boost operation:

$$V_1 = V_{\text{in}} \quad V_2 = \frac{(d_{\text{p}} - 1)V_1}{d_{\text{p}}} \tag{A.3}$$

Therefore, (A.2) can be rewritten as:

$$V_1 = \frac{(L^2 - M^2)}{L + M \frac{(d_{\text{p}} - 1)}{d_{\text{p}}}} \frac{di_1}{dt} \tag{A.4}$$

Therefore, the equivalent inductance in mode 1 $L_{eq1}$ is expressed as:

$$L_{\text{eq1}} = \frac{(L^2 - M^2)}{L + M \frac{(d_{\text{p}} - 1)}{d_{\text{p}}}} \tag{A.5}$$

Following the same derivation logic, the equivalent inductances for the remaining modes are obtained and summarized in (A.6):

$$\begin{aligned}
L_{\text{eq1}} &= \frac{(L^2 - M^2)}{L + M \frac{(d_{\text{p}} - 1)}{d_{\text{p}}}} && \text{mode 1} \\
L_{\text{eq2}} &= L - M && \text{mode 2} \\
L_{\text{eq3}} &= \frac{(L^2 - M^2)}{L + M \frac{d_{\text{p}}}{(d_{\text{p}} - 1)}} && \text{mode 3} \\
L_{\text{eq4}} &= L - M && \text{mode 4}
\end{aligned} \tag{A.6}$$

Similarly, the equivalent inductance $L_{eq}$ when $d_p < 0.5$ can be derived based on the switching states in Fig. 35(b):

$$\begin{aligned}
L_{\text{eq1}} &= L - M && \text{mode 1} \\
L_{\text{eq2}} &= \frac{(L^2 - M^2)}{L + M \frac{(d_{\text{p}} - 1)}{d_{\text{p}}}} && \text{mode 2} \\
L_{\text{eq3}} &= L - M && \text{mode 3} \\
L_{\text{eq4}} &= \frac{(L^2 - M^2)}{L + M \frac{d_{\text{p}}}{(d_{\text{p}} - 1)}} && \text{mode 4}
\end{aligned} \tag{A.7}$$

By substituting $L_{eq}$ in (A.6) into the time domain equations, the coupled inductor current at $S_1$ turn-on time (mode 2 on time in Fig. 35(a) when $d_p > 0.5$) is derived as:

$$I_{\text{S1_coupleinductor}} = \frac{V_{\text{ACmax}} I_{\text{ACmax}}}{4V_{\text{in}}} + \frac{0.5T_{\text{s}}V_{\text{in}}[d_{\text{p}}L(1 - d_{\text{p}}) - M(1 - d_{\text{p}})^2]}{d_{\text{p}}(L^2 - M^2)} \tag{A.8}$$

Similarly, the coupled inductor current at $S_2$ turn-on time (mode 1 on time in Fig. 35(a) when $d_p > 0.5$) is given by:

$$I_{\text{S2_coupleinductor}} = \frac{V_{\text{ACmax}} I_{\text{ACmax}}}{4V_{\text{in}}} - \frac{0.5T_{\text{s}}V_{\text{in}}[d_{\text{p}}L(1 - d_{\text{p}}) - M(1 - d_{\text{p}})^2]}{d_{\text{p}}(L^2 - M^2)} \tag{A.9}$$

Following a similar procedure for $d_p < 0.5$ in Fig. 35(b), coupled inductor current at $S_1$ and $S_2$ turn-on time are calculated:

$$I_{\text{S1_coupleinductor}} = \frac{V_{\text{ACmax}} I_{\text{ACmax}}}{4V_{\text{in}}} + \frac{0.5T_{\text{s}}V_{\text{in}}[L(1 - d_{\text{p}}) - Md_{\text{p}}]}{(L^2 - M^2)} \tag{A.10}$$

$$I_{\text{S2_coupleinductor}} = \frac{V_{\text{ACmax}} I_{\text{ACmax}}}{4V_{\text{in}}} - \frac{0.5T_{\text{s}}V_{\text{in}}[L(1 - d_{\text{p}}) - Md_{\text{p}}]}{(L^2 - M^2)} \tag{A.11}$$